\documentclass[10pt,twocolumn,a4paper]{article}
\usepackage[T1]{fontenc}
\usepackage[hmargin=18mm,top=20mm,bottom=22mm,columnsep=5.5mm,footskip=10mm]{geometry}
\usepackage{newtxtext}
\usepackage{amsmath,amssymb,bm}
\usepackage{microtype,graphicx,xcolor}
\usepackage{array,booktabs,multirow,tabularx,enumitem,placeins}
\usepackage[ruled,longend,noline]{algorithm2e}
\usepackage[numbers,sort&compress]{natbib}
\usepackage[font=small,labelfont=bf,labelsep=period,skip=5pt]{caption}
\usepackage{titlesec}
\usepackage{hyperref}
\definecolor{ink}{HTML}{144D66}
\titleformat{\section}{\large\bfseries\centering}{\thesection}{.55em}{}
\titleformat{\subsection}{\fontsize{11}{12}\selectfont\bfseries}{\thesubsection}{.55em}{}
\titlespacing*{\section}{0pt}{11pt plus 2pt minus 2pt}{5pt}
\titlespacing*{\subsection}{0pt}{8pt plus 2pt minus 1pt}{3pt}
\newcommand{\benchmark}{MATE-CAD}
\newcommand{\naturaltext}{Natural-Text}
\newcommand{\engineering}{Engineering-Text}
\newcommand{\clip}[1]{\left[#1\right]_{0}^{1}}

\newcommand{\manuscripttitle}{MATE-CAD: Mechanical Assembly Testing and Evaluation for CAD Generation}
\newcommand{\manuscriptkeywords}{Assembly benchmark, CAD assembly generation, Mechanical relations, Geometric evaluation, Multimodal input}
\newcommand{\authormark}[1]{\texorpdfstring{\textsuperscript{#1}}{}}
\newcommand{\manuscriptauthors}{%
  Fengxiao Fan\authormark{1}, Fan Sang\authormark{1}, Xiaolong Yin\authormark{1},
  Ruofeng Tong\authormark{1}, Min Tang\authormark{1}, Peng Du\authormark{2\textdagger}}
\renewenvironment{abstract}{%
  \centerline{\bfseries Abstract}
  \setlength{\leftmargini}{10pt}
  \setlength{\topsep}{5pt}
  \begin{quote}\fontsize{9}{10}\selectfont
}{%
  \end{quote}
}
\renewcommand{\footnoterule}{\kern-3pt\hrule width 5pc\kern2.6pt}
\newcommand{\manuscriptabstract}{%
A generated CAD assembly can look correct yet connect its parts incorrectly or permit the wrong motion. We introduce MATE-CAD (Mechanical Assembly Testing and Evaluation for CAD Generation), a benchmark that evaluates part geometry and mechanical relationships together. We curate 411 complete assemblies and 2,668 two-part assemblies from Fusion 360 Gallery. For each assembly, we derive paired natural and engineering descriptions from rendered views and CAD records to vary the input detail while keeping the reference fixed. Whole-assembly normalization accounts for differences in scale and pose while preserving relative dimensions. A shared correspondence between part instances links part overlap to connectivity, relative pose, physical consistency, and kinematic agreement. A further 57 executable specifications test how mechanisms respond to changes in design parameters and drive inputs. We compare eight language models, four input conditions, and three CAD backends in separate experiments. Models with nearly identical part overlap can differ substantially in physical consistency. On 200 assemblies, adding dimensions and joint information to natural descriptions raises the mean Assembly Quality Score for Codex with GPT-6.1 Sol from 0.410 to 0.665.
The MATE-CAD dataset and evaluation code are available at \url{https://562590763.github.io/MATE-CAD-Benchmark/}.
}

\hypersetup{
  pdftitle={\manuscripttitle},
  pdfauthor={\manuscriptauthors},
  pdfsubject={CAD assembly generation and evaluation},
  pdfkeywords={\manuscriptkeywords},
  colorlinks=true,linkcolor=ink,citecolor=ink,urlcolor=ink
}
\begin{document}
\raggedbottom
\twocolumn[{%
  \centering
  \vspace*{43pt}
  {\Large\bfseries\manuscripttitle\par}
  \vspace{16pt}
  {\large\bfseries\manuscriptauthors\par}
  \vspace{5pt}
  \textsuperscript{1}Zhejiang University, China\\
  \textsuperscript{2}State Key Lab of CAD and CG, Zhejiang University, China\\
  \href{mailto:dp@zju.edu.cn}{\textcolor{black}{dp@zju.edu.cn}}\par
  \vspace{30pt}
}]
\begingroup
  \renewcommand{\thefootnote}{\fnsymbol{footnote}}
  \footnotetext[2]{Corresponding author.}
\endgroup
\begin{abstract}
\manuscriptabstract
\end{abstract}
\section{Introduction}
\label{sec:intro}

CAD agents now generate multi-part models from text or images~\cite{caddesigner,articad,assemcad,procedura}. In a mechanical assembly, these parts must fit together and satisfy their motion constraints: a shaft must fit its bearing, and a hinge must rotate about its intended axis. Evaluation therefore needs both component geometry and mechanical relationships.

\begin{figure*}[!t]
\centering
\includegraphics[width=\linewidth]{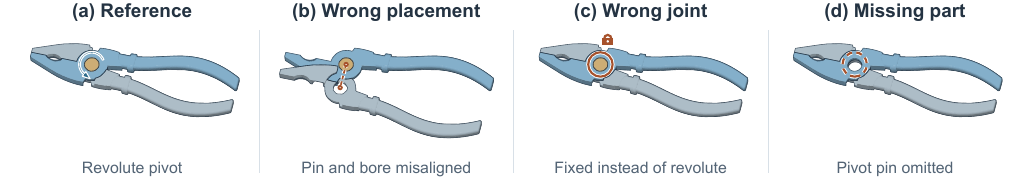}
\caption{Similar exteriors can conceal different assembly errors. \benchmark{} links individual solids to their connections, relative placements, physical consistency, and allowable motion.}
\label{fig:teaser}
\end{figure*}

Recent benchmarks assess generated parts, placements, specification fulfillment, and physical behavior through geometric measurements, engineering rubrics, or simulation~\cite{cadbench,benchcad,assemcad,p3d,realcad,industrialcad,lmbuild,benchcad2}. Figure~\ref{fig:teaser} illustrates several assembly errors that can be difficult to detect from overall shape alone. Two assemblies can have the same assembled geometry yet behave differently when a connection is fixed instead of revolute. A missing fastener can also leave the overall shape nearly unchanged. Understanding such errors requires linking component-level geometry to the assembly's mechanical structure.

This comparison becomes difficult when generated parts differ from their references in names, local coordinate frames, or face numbering. Generated and reference part instances must first be matched so that geometry and mechanical relations can be evaluated using the same correspondence.

The available input creates a second source of variation. A natural description or static image may convey an assembly's exterior while leaving interfaces and motion implicit. More detailed specifications can make those relationships explicit. Paired inputs for the same reference are therefore needed to study how specification detail affects geometric and mechanical reconstruction.

We introduce \benchmark{} to bring these comparisons together. Curated complete assemblies provide the main testbed, paired descriptions control textual detail, and a shared evaluation protocol connects generated solids to reference relations. Two auxiliary datasets extend the study to local two-part generation and specified mechanism behavior.

With CAD-Agent, GPT-6 Astra and Gemini 4 Neon achieve nearly identical mean part overlap scores (0.472 and 0.474). Their physical consistency scores differ by approximately 0.13 (0.974 versus 0.845). In experiments with Codex, adding dimensions and joint information to natural descriptions yields the largest gain in physical consistency, followed by comparable gains in kinematics and connectivity.

Our contributions are:
\begin{itemize}[leftmargin=*,itemsep=2pt,topsep=3pt]
\item We curate 411 complete and 2,668 two-part assemblies from Fusion 360 Gallery~\cite{joinable} through geometric, structural, and physical screening, preserving geometry and mechanical relations, and provide 57 complementary executable functional specifications.
\item We develop an occurrence-aware evaluation protocol that links part geometry to connectivity, relative pose, physical consistency, and allowable motion. Whole-assembly normalization removes global scale and pose differences while preserving relative part dimensions and placements.
\item We provide paired \naturaltext{} and \engineering{} descriptions through evidence-grounded annotation and selective dimensional and relational enrichment, enabling controlled input-detail comparisons under the same geometric and mechanical evaluation.
\end{itemize}

\section{Related Work}
\label{sec:related}

\subsection{CAD Assembly Generation}

CAD generation has developed through construction sequences~\cite{fusion,deepcad} and direct boundary-representation (B-Rep) synthesis~\cite{solidgen,brepgen}, supported by geometric corpora such as ABC~\cite{abc}. Text2CAD, GenCAD, and CAD-Recode condition generation on text, images, and point clouds, respectively~\cite{text2cad,gencad,cadrecode}. Agents based on large language models (LLMs) generate editable CAD programs: CADCodeVerify and CADDesigner refine programs through execution or visual feedback~\cite{cadcodeverify,caddesigner}, while TraceCAD uses persistent failure evidence and localized repair~\cite{tracecad}.

Extending these programs to assemblies requires an explicit account of how parts interact. ArtiCAD plans connectors~\cite{articad}, AssemCAD uses typed ports and mates~\cite{assemcad}, and Embodied CAD incorporates solver feedback~\cite{embodied}. Procedura combines procedural part graphs, verifiable mates, and articulation~\cite{procedura}. These representations make mechanical relationships available for evaluation alongside solid geometry.

\subsection{Assembly Generation Benchmarks}

Part-level benchmarks establish several ingredients for evaluating these programs. CADBench compares geometric fidelity, executability, and program compactness across modalities~\cite{cadbench}; BenchCAD evaluates industrial part reasoning, generation, and editing~\cite{benchcad}. Text2CAD-Bench pairs geometric and procedural descriptions~\cite{text2cadbench}, extending the study of input detail introduced by Text2CAD's annotation hierarchy~\cite{text2cad}.

Assembly benchmarks broaden both the target structures and the evidence used to judge them. AssemBench combines execution success with LLM-based assembly-preservation checks and vision--language model (VLM) engineering judgments~\cite{assemcad}. MUSE supplies a design description and an assembly graph as input, then uses B-Rep analysis to evaluate component correspondence, connectivity, interface types, and clearances, with a VLM assessing functional consistency~\cite{muse}. P3D-Bench measures distinct-part recovery and geometric similarity~\cite{p3d}; RealCADBench combines exported-model overlap with visual-semantic identity~\cite{realcad}. IndustrialCAD-1400 emphasizes visible specification fulfillment in text-generated industrial Blender scenes~\cite{industrialcad}. For reference-based reconstruction, BenchCAD 2.0 measures part geometry and placement in supplied-part and generated-part assembly tasks~\cite{benchcad2}. Table~\ref{tab:related} summarizes the tasks and evaluation criteria of these benchmarks.

\begin{table*}[!t]
\centering\small
\setlength{\tabcolsep}{2.8pt}
\renewcommand{\arraystretch}{1.16}
\newcommand{\tabyes}{\ensuremath{\checkmark}}
\newcommand{\tabno}{--}
\begin{tabularx}{\textwidth}{@{}l>{\raggedright\arraybackslash}X*{8}{c}@{}}
\toprule
 & \multicolumn{2}{c}{Task and input} & \multicolumn{7}{c}{Evaluation}\\
\cmidrule(lr){2-3}\cmidrule(l){4-10}
\multirow{2}{*}[-1pt]{Benchmark} & Assembly & Text & Part & Part & Reference
 & Part & Joint & Executable & LLM/VLM\\[-2pt]
 & task & detail & shape & pose & graph & interference & motion & function tests & judge\\
\midrule
AssemBench~\cite{assemcad} & Text (+ image) to assembly
 & \tabno & \tabno & \tabno & \tabno & \tabno & \tabno & \tabno & \tabyes\\
MUSE~\cite{muse} & Text + graph to assembly
 & \tabno & \tabno & \tabno & \tabyes & \tabyes & \tabno & \tabno & \tabyes\\
P3D-Bench~\cite{p3d} & Text + image to assembly
 & \tabno & \tabyes & \tabno & \tabno & \tabno & \tabno & \tabno & \tabyes\\
RealCADBench~\cite{realcad} & Reconstruct CAD
 & \tabno & \tabno & \tabno & \tabno & \tabno & \tabno & \tabno & \tabyes\\
IndustrialCAD-1400~\cite{industrialcad} & Text to Blender scenes
 & \tabno & \tabno & \tabno & \tabno & \tabno & \tabno & \tabno & \tabyes\\
BenchCAD 2.0~\cite{benchcad2} & Build or place parts
 & \tabno & \tabyes & \tabyes & \tabno & \tabno & \tabno & \tabno & \tabno\\
LMBuild~\cite{lmbuild} & Mesh construction
 & \tabyes & \tabno & \tabno & \tabno & \tabyes & \tabyes & \tabyes & \tabyes\\
CADEngBench-A~\cite{cadeng} & Joints on given parts
 & \tabno & \tabno & \tabyes & \tabno & \tabno & \tabyes & \tabno & \tabno\\
\midrule
\textbf{\benchmark{}} & Text/image to assembly
 & \tabyes & \tabyes & \tabyes & \tabyes & \tabyes & \tabyes & \tabyes & \tabno\\
\bottomrule
\end{tabularx}
\caption{Comparison of assembly benchmarks by task, input, and evaluation. The tasks range from generating complete assemblies to predicting joints on supplied parts. Text detail denotes descriptions of the same target at different levels of detail. The evaluation separates part shape from assembled placement and distinguishes which parts are connected from how they can move. Executable function tests assess whether the resulting mechanism achieves the specified behavior, as in \benchmark{}'s Functional Synthesis task.}
\label{tab:related}
\end{table*}

\subsection{Executable Engineering Evaluation}

Executable checks provide a way to examine those relations directly. CADTests verifies prompt requirements through assertions~\cite{cadtests}, and CADEngBench-A evaluates joint retrieval, entity grounding, and motion on supplied body pairs~\cite{cadeng}. Beyond CAD reconstruction, LMBuild evaluates mesh-based structures through geometric, semantic, kinematic, and simulation tests, including functional specifications and assembly sequences~\cite{lmbuild}.

Prior work addresses geometric reconstruction, assembly structure, joint prediction on supplied parts, and evaluation against functional specifications. \benchmark{} evaluates newly generated complete B-Rep assemblies through a shared occurrence correspondence that links part geometry to connectivity, relative pose, physical consistency, and allowable motion. Paired text profiles further expose how input detail affects this geometric and mechanical agreement, while functional specifications extend the study to behavior across different designs.

\section{Benchmark Construction}
\label{sec:benchmark}

\begin{figure*}[t]
\centering
\includegraphics[width=0.97\linewidth]{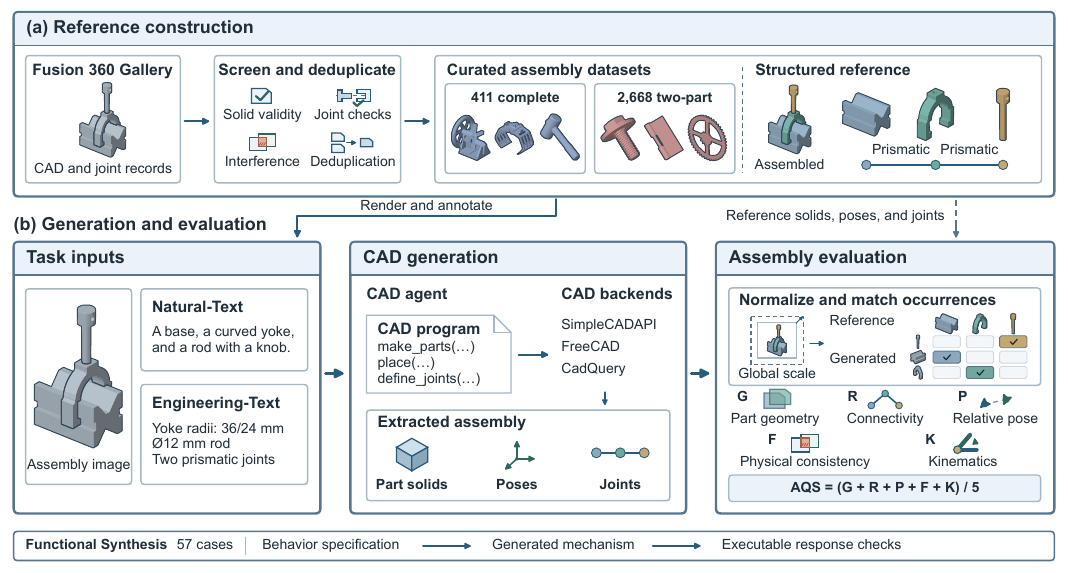}
\caption{Overview of \benchmark{}. (a) We screen and deduplicate Fusion 360 assemblies to obtain CAD references, then render and annotate them to create assembly images and paired text descriptions. (b) CAD agents generate executable programs from the selected inputs. We extract part solids, poses, and joints from the resulting assemblies and compare them with the references after assembly-level normalization and occurrence matching. Functional Synthesis instead uses executable checks to test whether the generated mechanism exhibits the specified behavior.}
\label{fig:pipeline}
\end{figure*}

\benchmark{} uses complete assemblies to compare language models, input conditions, and CAD backends. Each comparison uses a fixed set of references. Two auxiliary datasets test local connections in two-part assemblies and mechanism behavior under functional specifications. Figure~\ref{fig:pipeline} shows how we turn curated CAD assemblies into task inputs and use the same assemblies as references for evaluation.

\subsection{Datasets and Generation Tasks}

We use the Complete Assemblies dataset to study end-to-end assembly generation from text or images. Its \emph{Text-to-Assembly} and \emph{Image-to-Assembly} subtasks share the same output: a CAD program that creates all part solids, places them, and defines their connections. Within the text subtask, each case provides \naturaltext{} and \engineering{} descriptions to vary specification detail. The image subtask provides a single image of the reference assembly. The combined-input condition pairs this image with \engineering{}. These conditions share the same reference and evaluation criteria, enabling controlled comparisons of input modality and textual detail.

The auxiliary datasets examine two aspects of this full generation problem. \emph{Pairwise Text-to-Assembly} requires generating both components and their connection from a two-part assembly description, testing local geometry and mechanical relationships. \emph{Functional Synthesis} requires generating a mechanism from a behavior specification. Whereas the complete and pairwise tasks compare outputs with reference assemblies, the functional task checks whether the mechanism satisfies the specified behavior, without requiring a particular geometric realization.

Table~\ref{tab:tasks} summarizes the generation tasks and input subtasks. We also provide a \emph{Given-Parts} diagnostic using the real assembly references: the system receives exact part STEP files and an engineering description, but not reference placements or joint records, and must place and connect the supplied parts without changing their geometry. Comparing this setting with full generation separates the challenge of assembling known components from that of creating the components themselves; it reuses the existing references rather than defining another dataset.

\subsection{Curating Real Assembly References}

We start from the Assembly and AssemblyJoint collections of the Fusion 360 Gallery dataset~\cite{joinable}. The collections contain 8,251 complete assembly records and 19,156 two-part joint sets, respectively. The complete-assembly pipeline processes all Assembly records. The pairwise pipeline uses all 3,835 joint sets in AssemblyJoint's official Test and Uniform Test partitions as its candidate pool.

For both sources, we convert the component geometry and relation records into a shared representation,
\begin{equation}
\mathcal A=(\mathcal B,\mathcal O,\mathcal T,\mathcal J),
\end{equation}
where $\mathcal B$ stores part geometry definitions, $\mathcal O$ lists their physical instances (called occurrences), $\mathcal T=\{T_i\in SE(3)\}$ gives each occurrence's position and orientation, and $\mathcal J$ records mechanical connections. Repeated occurrences reference the same shape in $\mathcal B$ but retain separate placements. Each joint records its endpoint occurrences, type, part-local attachment frames, and motion limits. The reference thus specifies both the assembled configuration and the relative motion permitted between parts, supporting the geometric and mechanical comparisons in Section~\ref{sec:evaluation}.

Complete-assembly screening first requires at least two visible occurrences, available STEP geometry, resolvable joint annotations, and a connected assembly relation graph. The graph combines joint and contact edges with rigid connections between bodies in the same component instance. We check component and occurrence references, placement transforms, joint endpoints, and referenced geometry before constructing the reference assembly. Each part must then load as a nonempty, valid B-Rep containing exactly one solid. Physical checks reject excessive inter-part penetration at the reference assembly pose. We also reconstruct the annotated joint constraints and verify that they can be satisfied simultaneously. When all movable joint coordinates have finite source-specified limits, we sample configurations within those limits to check interference and constraint satisfaction.

Pairwise candidates undergo metadata and solid-validity checks as well. Before CAD-kernel processing, we exclude candidates whose combined face-and-edge count or larger-to-smaller bounding-box diagonal ratio exceeds its 99th percentile across metadata-valid AssemblyJoint records. To retain plausible mating configurations, intersection volume must be at most $10^{-6}$ of the smaller body's volume, and minimum separation at most $0.005$ of the larger body's bounding-box diagonal. These conditions reject excessive overlap and disconnected pairs.

Geometric deduplication is then applied separately to both datasets, retaining one representative per group. This process yields 411 complete assemblies with 2--57 occurrences and 2,668 two-part assemblies. Their joints span fixed, revolute, prismatic, cylindrical, planar, ball, and pin-slot motion. A two-part joint set can provide alternative admissible connections, which we preserve as reference alternatives; complete-assembly joints instead apply simultaneously.

\begin{table*}[t]
\centering\small
\setlength{\tabcolsep}{5pt}
\begin{tabularx}{\textwidth}{@{}>{\raggedright\arraybackslash}p{39mm}>{\raggedright\arraybackslash}p{61mm}>{\raggedright\arraybackslash}X@{}}
\toprule
Task / input condition & Supplied input & Required result\\
\midrule
Text-to-Assembly & Natural-Text or Engineering-Text & All part solids, their placements, and joints\\
Image-to-Assembly & Image of the complete assembly & All part solids, their placements, and joints\\
Text + Image & Engineering-Text and assembly image & All part solids, their placements, and joints\\
Pairwise Text-to-Assembly & Description of a two-part assembly & Both part solids, their placements, and joint\\
Functional Synthesis & Behavior specification, parameters, and drives & A mechanism that produces the specified response as parameters and drives change\\
Given-Parts (diagnostic) & Engineering-Text and unordered part STEP files & Placements and joints for the supplied parts, whose geometry remains unchanged\\
\bottomrule
\end{tabularx}
\caption{Task inputs and required results. The first three rows are input conditions for complete-assembly generation. The pairwise and functional datasets support the two auxiliary tasks; Given-Parts supplies exact components as a diagnostic.}
\label{tab:tasks}
\end{table*}

\subsection{Functional Specifications}

For Functional Synthesis, the evaluation target is an executable behavior specification rather than a reference shape. We construct 57 cases, each defining design parameters, input motions (drives), and executable checks on the mechanism's response. The cases cover serial transmissions, branched and closed-loop mechanisms, multiple-input arrangements, and nonlinear motion profiles.

A transmission case, for example, can require a prescribed relationship between input rotation and output displacement over several parameter settings. The evaluator varies the input motion or design parameters and measures whether the generated mechanism continues to satisfy that relationship. Response and constraint errors thus evaluate functional equivalence across designs, beyond agreement at a single assembly configuration.

\subsection{Composition and Difficulty}

Table~\ref{tab:data} summarizes Complete Assemblies and Pairwise Assemblies by difficulty. For complete assemblies, we distinguish Low (2--5), Middle (6--15), and High (16 or more) by the number of part occurrences. Pairwise cases always contain two parts, so we instead use the total number of B-Rep faces and edges across both parts, with thresholds of 68 and 172.

The complete and pairwise references establish the targets for reconstruction; the functional specifications define the targets for behavioral testing. For the two real-assembly datasets, the next section describes how we turn reference evidence into paired textual inputs. These inputs vary the detail supplied to the generator while keeping the reconstruction target fixed.

\begin{table}[t]
\centering\small
\begin{tabular*}{\columnwidth}{@{\extracolsep{\fill}}lrrrr@{}}
\toprule
Dataset & Low & Middle & High & Total\\
\midrule
Complete & 207 & 120 & 84 & 411\\
Pairwise & 949 & 887 & 832 & 2,668\\
\bottomrule
\end{tabular*}
\caption{Composition of the reference-based datasets by difficulty. Both text profiles cover all 3,079 cases.}
\label{tab:data}
\end{table}

\section{Text Annotation Pipeline}
\label{sec:annotation}

\begin{figure}[!t]
\centering
\includegraphics[width=0.90\linewidth]{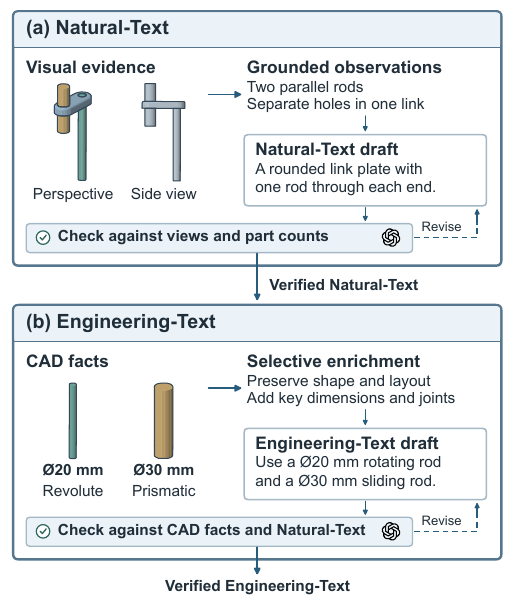}
\caption{Two-stage text annotation. We write \naturaltext{} from rendered views and part counts, then enrich the verified description with selected dimensions and joint information to produce \engineering{}. Each draft is checked against its source evidence and revised as needed.}
\label{fig:annotation}
\end{figure}

The CAD references contain more detail than a typical user request. An input must convey enough structure to guide generation while allowing the system to construct its own geometry. Inspired by the text annotation approaches of Text2CAD and Text2CAD-Bench~\cite{text2cad,text2cadbench}, we use a shared pipeline to generate two descriptions for each complete and two-part assembly. \naturaltext{} captures visible shape and organization; \engineering{} adds selected dimensions and mechanical relations. The two profiles keep the reference fixed while varying the information available for reconstruction. Figure~\ref{fig:annotation} follows the annotation of a two-pin link assembly from visual observations to a verified engineering description.

\subsection{Natural-Text Generation}

For text annotation, we use perspective and orthographic renderings of each reference assembly, along with a view in which occurrences are distinguished by color. These assembly views preserve the relative sizes and placements of the parts. We also use a separate view showing the distinct parts individually, with each part scaled independently to keep small components and geometric details visible. The images are accompanied by CAD-derived metadata specifying the counts of occurrences and distinct parts, along with how many times each part is used.

A multimodal language model converts this evidence into short statements about overall form, component inventory, distinctive features, visible interfaces, and spatial arrangement. Each statement identifies its supporting views, while uncertain interpretations are recorded separately. These statements and the CAD-derived counts are then supplied to a language model to generate a standalone design request, progressing from the overall assembly and part inventory to component shapes and their arrangement. The resulting \naturaltext{} describes what to construct without exact dimensions, hidden joint specifications, or API-specific modeling instructions.

\subsection{Engineering-Text Enrichment}

Once the natural description passes verification, the pipeline adds information that static views cannot reliably specify. Solid geometry provides overall assembly and part dimensions and geometric feature measurements, such as cylinder radii. Assembly records provide occurrence counts, identify components held fixed, and specify joint endpoints, types, and active motion limits. We form one geometry summary per distinct part and record how many times that part is used. Joint records are grouped by endpoint occurrences, joint type, and enabled motion-limit settings. Each summary entry records how many joint records it represents. Temporary part labels link the geometry summaries to the joint records. This yields a compact part-and-connection summary for text generation.

A language model combines this summary with the verified \naturaltext{} to produce \engineering{}. The model retains the component vocabulary used in \naturaltext{} and replaces the summary's temporary labels with descriptive component names. It preserves the overall form, adds selected dimensions that clarify scale and interfaces, and specifies the essential connections and allowed motion. Secondary dimensions and repetitive details may remain implicit. For pairwise cases, the model presents the joint annotations as alternative ways to connect the same two parts. The resulting text remains a standalone design request rather than a CAD construction sequence.

\subsection{Consistency Checking and Refinement}

Automatic checks first verify part counts and reject internal dataset or CAD identifiers. For \engineering{}, they also check that the text states joint counts, millimeter units, and required joint types. A subsequent model pass examines whether each description agrees with its source evidence. For \naturaltext{}, the model extracts the occurrence and distinct-part counts, repetitions, and coarse arrangement from the text, then compares them with the images and CAD-derived counts. For \engineering{}, it compares the stated dimensions, key connections, and motion requirements with the extracted CAD facts, and checks that the description preserves the overall form and components described in \naturaltext{}. The resulting verification feedback guides revisions to descriptions that do not pass these checks.

For \naturaltext{}, this feedback flags unsupported observations and provides contradiction notes. We then remove the rejected observations and ask the language model to regenerate the complete description from the remaining observations, the CAD-derived counts, and those notes. The revised description is checked against the images again.

For \engineering{}, the feedback identifies conflicting measurements, unsupported claims, and missing key relations. We then re-prompt the model with the current description, the verified \naturaltext{}, the CAD fact summary, and this feedback. The model rewrites the description, correcting conflicting dimensions or connections, adding omitted essential information, and removing unsupported details while preserving consistent content. Each replacement undergoes the same automatic and semantic checks, and only a passing description is retained.

\section{Assembly Evaluation}
\label{sec:evaluation}

The CAD assemblies used to construct the text descriptions also serve as references for evaluating the generated results. This comparison must go beyond individual part shapes: the parts must also be arranged and connected correctly, fit together without excessive interference, and permit the intended motion. We therefore evaluate five complementary dimensions---part geometry, connectivity, relative pose, physical consistency, and kinematics---using the same criteria for text and image inputs (Table~\ref{tab:metrics}).

\begin{table*}[t]
\centering\small
\setlength{\tabcolsep}{5pt}
\begin{tabularx}{\textwidth}{@{}>{\raggedright\arraybackslash}p{31mm}>{\raggedright\arraybackslash}p{51mm}>{\raggedright\arraybackslash}X@{}}
\toprule
Measurement & Target property & Interpretation\\
\midrule
SUC: success rate & Valid, evaluated assembly & Fraction of cases with a valid assembly and a completed evaluation\\
$G$: Part-IoU & Part shape and completeness & Volume-weighted part IoU with penalties for missing and extra parts\\
Part-CD & Surface discrepancy & Mean normalized Chamfer distance between matched parts\\
$R$: graph F1 & Connected occurrence pairs & Edge precision and recall; independent of joint type\\
$P$: relative pose & Nominal inter-part arrangement & Symmetry-aware relative rotation and translation\\
$F$: physical quality & Global physical consistency & Excess penetration, constraint residual, and DOF error\\
$K$: kinematic quality & Permitted local and driven motion & Motion subspaces, limits, and driven trajectories\\
AQS & Overall assembly quality & Unweighted mean of $G,R,P,F,K$\\
Functional quality & Specified input--output behavior & Behavior checks under parameter and drive changes\\
\bottomrule
\end{tabularx}
\caption{Evaluation of agent-generated assemblies. The success rate (SUC) is the fraction of cases with valid, successfully evaluated assemblies. Their quality is assessed by $G,R,P,F,K$, whose unweighted mean defines the Assembly Quality Score (AQS). Surface distances provide complementary shape measurements, while Functional Synthesis is evaluated against behavior specifications.}
\label{tab:metrics}
\end{table*}

\subsection{Assembly Representation Extraction}

To evaluate the assemblies constructed by agent-generated programs, we implement adapters for three CAD backends: SimpleCADAPI, FreeCAD, and CadQuery. Because these backends represent components and constraints through different native objects, each adapter reads the assembly produced by program execution and converts it into the shared representation of Section~\ref{sec:benchmark}. The resulting records link part geometry and occurrences to their placements and mechanical relations, providing the quantities required for comparison with the reference.

During extraction, each occurrence remains linked to its part definition, so repeated components retain distinct placements and joint endpoints even when they share the same geometry. Placements are composed along the assembly hierarchy, and joint attachment frames and motion limits are converted to consistent coordinate and unit conventions.

The treatment of mechanical relations depends on what the backend represents. SimpleCADAPI and FreeCAD expose joints through their assembly objects. CadQuery's geometric solver constraints do not uniquely determine mechanical motion, so its adapter instead reads explicitly declared joint metadata.

\subsection{Normalization and Correspondence}

The shared representation makes these quantities comparable, but the generated occurrence identifiers may differ from those of the reference. We therefore establish occurrence correspondence before comparing geometry and mechanical relations. First, we normalize overall size without changing relative part dimensions. Let the reference and generated assemblies contain $n$ and $m$ occurrences, respectively, with solids denoted by $\{B_i\}_{i=1}^{n}$ and $\{\widehat B_j\}_{j=1}^{m}$. For text and image generation, a single scale factor aligns their total material volumes:
\begin{equation}
s=\left(\frac{\sum_{i=1}^{n}V(B_i)}
                 {\sum_{j=1}^{m}V(\widehat B_j)}\right)^{1/3}.
\label{eq:scale}
\end{equation}
We apply $s$ uniformly to all generated part solids and their assembled positions, preserving relative part dimensions and spatial arrangement. Joint attachment positions, linear motion limits, and trajectory translations are scaled consistently; rotations and angular limits remain unchanged. Given-Parts instead uses $s=1$ because the supplied geometry must remain unchanged.

We next register each generated/reference part pair using deterministic surface samples, principal-inertia initializations, and rigid ICP~\cite{icp}. The resulting candidate alignments are compared using solid IoU computed from Boolean intersection and union volumes. We retain the alignment $Q_{ij}$ with the highest IoU and denote its score by $u_{ij}$. We then solve a linear assignment problem~\cite{assignment} to obtain a one-to-one occurrence matching $\mathcal M$ that maximizes $\sum_{(i,j)\in\mathcal M}u_{ij}$, adding zero-valued matches when occurrence counts differ. When repeated or geometrically identical parts admit several matchings with the same geometric score, we use their connectivity and assembled poses to distinguish the alternatives.

After normalization and matching, we evaluate five dimensions: part geometry ($G$), connectivity ($R$), relative pose ($P$), physical consistency ($F$), and kinematics ($K$). These scores use the same assembly representation and occurrence correspondence to compare geometric and mechanical agreement.

\subsection{Geometric Quality}

Geometry quality $G$ uses the occurrence correspondence to compare part shape and completeness. Local registration removes differences in the parts' coordinate frames, so this comparison isolates shape from assembled placement. To reflect how much of the assembly's geometry each part represents, we weight its IoU by its reference volume. Let $\mathcal U$ index the unmatched generated occurrences. We define
\begin{equation}
G=\frac{\sum_{(i,j)\in\mathcal M}V(B_i)\,u_{ij}}
        {\sum_{i=1}^{n}V(B_i)+\sum_{j\in\mathcal U}V(s\widehat B_j)}.
\label{eq:geometry}
\end{equation}
Only matched pairs contribute to the numerator. The denominator sums the volumes of all reference parts, including those left unmatched, and adds the scaled volume of any extra generated parts.

IoU measures volumetric overlap but does not directly quantify surface displacement. We therefore report Part-CD as a complementary measure. For each matched part pair, we sample both surfaces, compute the mean nearest-neighbor distance in each direction, and average the two values. To make this distance comparable across part sizes, we divide by the larger of the two parts' inertia-based length scales,
\begin{equation}
\ell(B)=\sqrt{\frac{6\operatorname{tr}(I_B)}{m_B}},
\end{equation}
where $I_B$ is the central inertia tensor at uniform density and $m_B$ is its mass. The length $\ell(B)$ is rotation invariant and scales linearly with geometry. Part-CD is the mean of these normalized distances across all matched pairs.

\subsection{Connectivity and Relative Pose}

Connectivity score $R$ evaluates whether joints connect the correct pairs of occurrences. We use the occurrence correspondence $\mathcal M$ to compare generated joint endpoints with their reference counterparts; a connection is correct when both endpoints match, regardless of their order. Let $E$ and $\widehat E$ record the reference and generated endpoint pairs as multisets, retaining a separate entry for each joint even when several joints connect the same pair. Mapping the generated endpoints through $\mathcal M$ gives $\widehat E_{\mathcal M}$. We compute $R$ as graph F1:
\begin{equation}
R=\frac{2\,|E\cap\widehat E_{\mathcal M}|}{|E|+|\widehat E|}.
\end{equation}
The intersection counts correctly connected joints, using each joint at most once. The denominator includes every reference and generated joint, so missing and extra connections both reduce $R$. Connections involving an unmatched generated occurrence are counted as extra. When neither assembly contains joints, we set $R=1$.

Connectivity specifies which occurrences are linked, but not how they are arranged relative to one another. To evaluate this arrangement without penalizing differences in global position or orientation, we define pose quality $P$ using the relative transforms between matched occurrences. For each pair of matched reference occurrences $i,k$, the transform $T_i^{-1}T_k$ expresses the position and orientation of occurrence $k$ relative to occurrence $i$. We compare this transform with that of the corresponding generated pair after local part registration, obtaining a rotation-angle error $\theta_{ik}$ and a Euclidean translation error $t_{ik}$. We use the bounding-box diagonal $D$ of the reference in its nominal assembled pose to normalize translation:
\begin{equation}
P=\frac{1}{|\mathcal P|}\sum_{(i,k)\in\mathcal P}
\left[1-\sqrt{\frac{\bigl(\clip{\theta_{ik}/\pi}\bigr)^{2}
                         +\bigl(\clip{t_{ik}/D}\bigr)^{2}}{2}}\right].
\label{eq:pose}
\end{equation}
Here $[\cdot]_0^1$ clips to $[0,1]$, and $\mathcal P$ contains all unordered pairs of reference occurrences for which both occurrences have generated matches. For geometrically symmetric parts, we select the local alignments giving the best combined rotation-and-translation agreement. This accounts for equivalent part orientations while retaining actual inter-part displacement. If fewer than two occurrences can be matched, no inter-part pose can be evaluated, and we assign $P=0$.

\subsection{Physical and Kinematic Agreement}

Correct connections and relative poses do not by themselves guarantee that parts fit together or that their joint constraints can be satisfied. Physical quality $F$ therefore considers excess penetration, constraint residuals, and disagreement in internal degrees of freedom (DOF).

Let $e_v$ be the overlap volume beyond the reference contact allowance, normalized by generated material volume. Let $e_c$ denote the constraint residual, with translational errors divided by the bounding-box diagonal of the generated part origins (or 1~cm if the diagonal is smaller) and rotational errors measured in radians. For each error, we take the largest value over the nominal configuration and applicable motion samples. To compare the freedom of parts to move relative to one another, we exclude the six modes of whole-assembly rigid motion from each ungrounded assembly. For the resulting reference and generated DOF counts $d$ and $\widehat d$, we define
\begin{equation}
e_d=\frac{|\widehat d-d|}{\max(1,\widehat d,d)}.
\end{equation}
Combining the three violations gives
\begin{equation}
F=1-\clip{\sqrt{e_v^2+e_c^2+e_d^2}}.
\label{eq:physical}
\end{equation}

The DOF term measures how much internal freedom remains, but does not identify the directions or axes of motion. Kinematic quality $K$ therefore compares the motion and finite range permitted by corresponding joints, together with driven trajectories when specified.

For the local comparison, we represent the instantaneous motion allowed by a joint as a subspace of six-dimensional rigid-body twists, expressed in registered part frames. A twist consists of translational and rotational components. With translations normalized by $D$ and unit direction $a$, translation along $a$ has twist $(a,0)$, whereas rotation about the line through $c$ in direction $a$ has twist $((c/D)\times a,a)$. The permitted twists form a subspace with orthonormal basis $U$ and projector $\Pi=UU^\top$. We compare the reference projector $\Pi$ with the generated projector $\widehat\Pi$ using
\begin{equation}
e_s=\sqrt{\frac{\|\widehat\Pi-\Pi\|_{\mathrm{F}}^2}
                       {\widehat r+r}},
\label{eq:subspace}
\end{equation}
where $\|\cdot\|_{\mathrm{F}}$ denotes the Frobenius norm and $r$ and $\widehat r$ are the reference and generated subspace dimensions. When both joints are fixed, neither permits relative motion, so their motion subspaces agree and we set $e_s=0$. The projector comparison is independent of the chosen basis, gives partial credit to shared motion directions, and distinguishes parallel rotation axes at different locations.

We apply this motion-subspace comparison to reference and generated joints whose endpoints correspond under $\mathcal M$. For each joint pair, we evaluate the error in both endpoint part frames and combine the two errors by root-mean-square (RMS). When the reference specifies finite motion limits, we also compare their lower and upper bounds, normalized by $D$ for translation and $\pi$ for rotation, using an RMS limit error. For a matched joint pair $\eta$, its similarity $k_{\eta}$ is one minus the RMS of its applicable motion and limit errors. We average these similarities to obtain $K_{\mathrm{local}}$. Swapping the two joint endpoints does not change the result when axes, limits, and motion are transformed consistently.

Local joint agreement does not fully determine the motion of a mechanism whose joints interact. For cases with reference trajectories, we therefore also compare the driven motion. At each required state, occurrence poses are expressed relative to a common matched anchor. We take the maximum rotation and translation errors across these poses and convert them to $K_{\mathrm{traj}}$ using the normalized error combination in Eq.~\eqref{eq:pose}. If the generated trajectory omits a required state, it does not reproduce the full prescribed motion, and we assign $K_{\mathrm{traj}}=0$. We then combine local and trajectory agreement as
\begin{equation}
K=1-\sqrt{\frac{(1-K_{\mathrm{local}})^2+
                       (1-K_{\mathrm{traj}})^2}{2}}.
\end{equation}
For cases without a reference trajectory, evaluation is limited to local joint agreement, so $K=K_{\mathrm{local}}$. If the reference contains joints but none has a generated counterpart, there is no corresponding motion to compare, and we assign $K=0$. Missing or extra connections are penalized by $R$, while $K$ measures motion agreement among connections that can be paired.

\subsection{Overall Assembly Quality}

The success rate (SUC) measures the proportion of requested cases for which the evaluator successfully scores a valid final assembly. Exporting a CAD model does not guarantee success: the exported model may contain invalid solid geometry or lack the assembly data needed to recover part placements and joints. If $N_s$ of $N$ requested cases are successfully evaluated, $\mathrm{SUC}=N_s/N$.

All five quality dimensions lie in $[0,1]$, with higher values indicating better agreement. Their unweighted mean defines the Assembly Quality Score:
\begin{equation}
\mathrm{AQS}=\frac{G+R+P+F+K}{5}.
\end{equation}
AQS summarizes overall assembly quality, while its five component scores indicate which geometric and mechanical aspects differ from the reference.

A pairwise case may admit several connection configurations for the same two parts. Algorithm~\ref{alg:reference_evaluation} evaluates the generated assembly against each reference alternative and reports AQS and its five components from the selected comparison. Across cases, we average AQS and its component scores over the $N_s$ successfully evaluated outputs. Failed cases remain in the SUC denominator but are excluded from quality averages.

\begin{algorithm}[!t]
\caption{Reference-based assembly evaluation}
\label{alg:reference_evaluation}
\small
\LinesNumbered
\DontPrintSemicolon
\KwIn{Generated assembly, reference alternative(s), and task}
\KwOut{Quality scores $(G,R,P,F,K)$ and overall AQS}
\For{each reference alternative}{
    Use $s=1$ for Given-Parts; otherwise use Eq.~\eqref{eq:scale}\;
    Scale the generated assembly by $s$\;
    Align each part pair and compute its IoU $u_{ij}$\;
    Find the one-to-one matching $\mathcal M$ maximizing total IoU\;
    Break matching ties using connectivity and pose\;
    Compute $G,R,P,F,K$ with the same matching $\mathcal M$\;
    Record their mean as AQS and the acceptance result\;
}
\eIf{any comparison passes the acceptance checks}{
    Select the passing comparison with the highest AQS\;
}{
    Select the comparison with the highest AQS overall\;
}
\Return the scores from the selected comparison\;
\end{algorithm}

\subsection{Functional Evaluation}

Functional Synthesis evaluates whether a generated mechanism satisfies its behavior specification, rather than whether it reconstructs a particular reference shape. We rebuild the mechanism under changes to design parameters and drive inputs, then check the resulting constraints and motion responses.

To measure how closely a feasible mechanism follows the specification at a tested setting, we compute the deviation $e_h$ of each of its $n_{\mathrm{resp}}$ quantitative responses from the allowed interval. The deviation is zero within the interval and is divided by a scale $\lambda_h$ derived from the required response, so quantities in different units can be compared. We define the quality of the response at that setting as
\begin{equation}
q=\left(1+\sqrt{\frac{1}{n_{\mathrm{resp}}}\sum_{h=1}^{n_{\mathrm{resp}}}(e_h/\lambda_h)^2}\right)^{-1}.
\end{equation}

A setting receives zero quality if the mechanism cannot be measured there or fails a feasibility check. Functional Quality (FQ) is the mean quality across the tested settings. Functional Success Rate (FSR) is the fraction of all cases whose outputs pass every mandatory check. Both measures are separate from reference-based AQS.

\begingroup
\renewcommand{\arraystretch}{0.90}
\section{Experiments}
\label{sec:experiments}

We evaluate CAD assembly generation through comparisons of language models, input conditions, and CAD backends. Complete Assemblies provides the primary testbed for these comparisons and for studying the effect of supplied part geometry. The two auxiliary datasets extend the evaluation to two-part generation and function-driven mechanism synthesis.

\begin{table*}[!t]
\centering\small
\setlength{\tabcolsep}{4pt}
\begin{tabular*}{\textwidth}{@{\extracolsep{\fill}}p{39mm}rrrrrrrr@{}}
\toprule
 & \multicolumn{2}{c}{Overall} & \multicolumn{5}{c}{Quality components} & \\
\cmidrule(lr){2-3}\cmidrule(l){4-8}
Language model & SUC & AQS & $G$ & $R$ & $P$ & $F$ & $K$ & Part-CD$\downarrow$\\
\midrule
GPT-6.1 Sol & 96.0\% & 0.635 & 0.463 & 0.735 & 0.408 & 0.861 & \textbf{0.708} & 0.0414\\
GPT-6 Astra & 96.5\% & \textbf{0.662} & 0.472 & 0.714 & \textbf{0.446} & \textbf{0.974} & 0.704 & \textbf{0.0391}\\
Claude Sonnet 5.5 & 91.5\% & 0.549 & 0.400 & 0.695 & 0.400 & 0.644 & 0.605 & 0.0487\\
Gemini 4 Neon & 92.0\% & 0.613 & \textbf{0.474} & 0.676 & 0.430 & 0.845 & 0.637 & 0.0430\\
Grok 4.7 & 91.0\% & 0.587 & 0.428 & 0.707 & 0.394 & 0.735 & 0.672 & 0.0459\\
Kimi K3 & \textbf{98.0\%} & 0.640 & 0.471 & 0.722 & 0.415 & 0.890 & 0.700 & 0.0415\\
Qwen3.8-Max & 92.5\% & 0.620 & 0.457 & \textbf{0.744} & 0.377 & 0.841 & 0.680 & 0.0427\\
DeepSeek-V4.1-Flash-1017 & 97.5\% & 0.462 & 0.330 & 0.505 & 0.407 & 0.581 & 0.485 & 0.0594\\
\bottomrule
\end{tabular*}
\caption{Comparison of eight LLMs in CAD-Agent on 200 complete assemblies with \engineering{} and SimpleCADAPI.}
\label{tab:systems_models}
\end{table*}

\subsection{Experimental Setup}
\label{sec:experiment_setup}

We construct a shared 200-case evaluation subset from Complete Assemblies for the main experiments. We sample proportionally across difficulty levels and joint-type combinations, obtaining 103 Low, 56 Middle, and 41 High cases. The subset spans fixed, revolute, and prismatic joints. It includes 122 assemblies with movable joints and 16 with specified motion limits. The CAD backend comparison uses a separately selected set of 200 assemblies supported by all three interfaces. For the auxiliary experiments, we randomly sample 200 cases from Pairwise Assemblies and use all 57 Functional Synthesis cases.

We use GPT-5.5 and GPT-5.6 Sol to annotate and verify \naturaltext{} and \engineering{}, respectively. We compare eight LLM backends in CAD-Agent. For the remaining experiments, we use Codex, a general-purpose coding agent, with GPT-6.1 Sol at high reasoning effort. Web search and network access within the execution sandbox are disabled for all Codex experiments. The default CAD backend is SimpleCADAPI 2.0.4b1 under Python 3.12.

We allow one initial attempt and up to four retries per case. Each attempt starts with a fresh workspace and conversation and receives only the inputs specified for that condition. We evaluate the first successful attempt. If none succeeds, CAD-Agent retains the latest evaluable assembly. Each attempt allows up to 50 decision rounds in CAD-Agent or 50 CAD program executions in Codex. Both agents can perform up to five visual inspections per attempt.

\subsection{Effect of the Language Model}

CAD-Agent is a coding agent built with LangGraph. It lets the LLM browse API documentation, read and edit Python files, execute the program, and inspect the resulting assembly. One decision round comprises one LLM response and all the tool calls it requests. For example, the model can request a code edit followed by execution in a single round. CAD-Agent runs the tools in order and returns their results before the next decision. In the current implementation, each render produces front, right, top, and isometric views and counts as one visual inspection. The model can examine any of these views repeatedly within that inspection.

When the conversation exceeds 120,000 characters of text, CAD-Agent compacts the history locally without an additional LLM call. It retains the task, API instructions, latest execution and rendering state, and up to three recent complete rounds that fit within the budget. For earlier rounds, it records tool names, file paths, and short excerpts from the model's responses. The model can reopen files and rendered views as needed.

Table~\ref{tab:systems_models} compares eight LLMs on the same 200 assemblies. Success rates range from 91.0\% to 98.0\%, with Kimi K3 achieving the highest SUC (196 of 200). GPT-6 Astra achieves the highest mean AQS (0.662) and leads in relative pose and physical consistency. GPT-6 Astra and Gemini 4 Neon achieve nearly identical part overlap ($G=0.472$ and $0.474$), yet their mean AQS values differ by about 0.05. Physical consistency alone accounts for over half of this gap ($F=0.974$ versus $0.845$). The component scores also distinguish connectivity from placement. Qwen3.8-Max most accurately identifies which parts are connected ($R=0.744$), while GPT-6 Astra more closely reproduces their relative positions and orientations ($P=0.446$ versus $0.377$). The eight models differ most in physical consistency and connectivity, two aspects of assembly quality that part geometry alone cannot capture.

\subsection{Assembly Size and Connectivity}

We use Codex with \engineering{} to examine how reconstruction quality varies with the number of part occurrences (Table~\ref{tab:complete_difficulty}). Mean AQS decreases from 0.713 on Low cases to 0.643 on Middle cases and 0.564 on High cases. All 56 Middle cases yield valid assemblies, compared with 36 of the 41 High cases.

\begin{table}[!t]
\centering\small
\setlength{\tabcolsep}{3pt}
\begin{tabular*}{\columnwidth}{@{\extracolsep{\fill}}lrrrr@{}}
\toprule
Metric & Low & Middle & High & Overall\\
\midrule
SUC & 98.1\% & 100.0\% & 87.8\% & 96.5\%\\
AQS & 0.713 & 0.643 & 0.564 & 0.665\\
\midrule
$G$ & 0.494 & 0.498 & 0.430 & 0.483\\
$R$ & 0.880 & 0.739 & 0.329 & 0.736\\
$P$ & 0.440 & 0.389 & 0.413 & 0.420\\
$F$ & 0.990 & 0.936 & 0.961 & 0.969\\
$K$ & 0.760 & 0.656 & 0.688 & 0.717\\
Part-CD$\downarrow$ & 0.0330 & 0.0407 & 0.0477 & 0.0380\\
\bottomrule
\end{tabular*}
\caption{Complete assemblies generated from \engineering{}, grouped by the number of part occurrences.}
\label{tab:complete_difficulty}
\end{table}

The Low and Middle groups have similar part overlap ($G=0.494$ and $0.498$), while connectivity drops from 0.880 to 0.739. For assemblies with 16 or more parts, $R$ falls to 0.329. With equal weights for the five components, connectivity accounts for 74\% of the AQS gap between the Low and High groups. Identifying the correct joint endpoints becomes particularly challenging in large assemblies.

\begin{figure}[!tb]
\centering
\includegraphics[width=0.90\columnwidth]{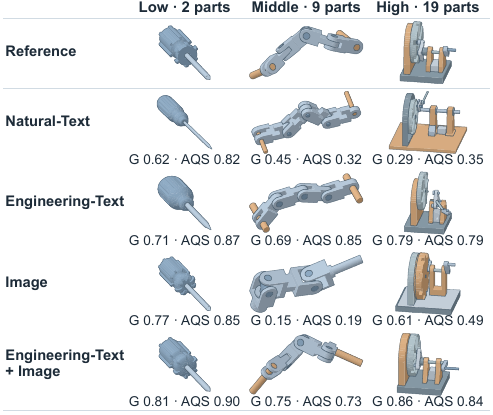}
\caption{Reconstructions of a hand tool, a linkage, and a crank mechanism under four input conditions. Each column shows the reference and four generated assemblies with their part geometry scores ($G$) and AQS.}
\label{fig:qualitative}
\end{figure}

\subsection{Input Modality and Text Granularity}

We generate each of the 200 assemblies from four inputs under the same model and CAD backend settings. Figure~\ref{fig:qualitative} shows examples for \naturaltext{}, \engineering{}, a single image, and \engineering{} paired with that image. Across these conditions, success rates range from 95.5\% to 98.0\%, while mean AQS ranges from 0.393 to 0.689 (Figure~\ref{fig:input_scores}).

Enriching \naturaltext{} with dimensions and joint information raises mean AQS from 0.410 to 0.665. Physical consistency improves the most, with $F$ rising from 0.396 to 0.969. The gains in kinematics and connectivity are comparable: $K$ increases from 0.451 to 0.717 and $R$ from 0.486 to 0.736. In the nine-part linkage in Figure~\ref{fig:qualitative}, the forked links and cylindrical pins resemble movable hinges. The engineering description specifies that all eight joints are fixed and identifies their endpoints. The generated linkage then recovers all eight connections with the correct joint types, raising AQS from 0.32 to 0.85.

An image alone gives higher part overlap than \naturaltext{} ($G=0.424$ versus $0.330$) and lower connectivity ($R=0.298$ versus $0.486$). In the 19-part crank mechanism, the image shows the wheel and its supports, while \engineering{} distinguishes the fixed and revolute joints on the triangular plate.

Combining \engineering{} with an image achieves the highest mean AQS of 0.689, with most of the improvement over \engineering{} alone attributable to better part geometry ($G$ increases from 0.483 to 0.555). For the 19-part crank mechanism, adding the image improves $G$ from 0.79 to 0.86 and AQS from 0.79 to 0.84. The nine-part linkage exhibits a similar improvement in part geometry ($G$ increases from 0.69 to 0.75). However, the decline in connectivity ($R$ decreases from 1.00 to 0.50) outweighs this geometric gain, reducing AQS from 0.85 to 0.73.

\begin{figure}[!tb]
\centering
\includegraphics[width=0.86\columnwidth]{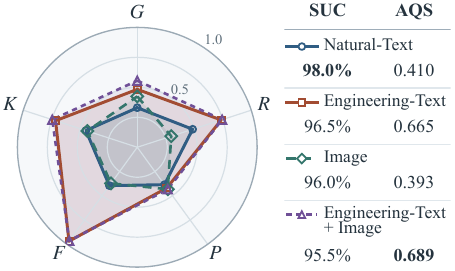}
\caption{Input modality and text granularity on 200 complete assemblies. The five axes show mean component scores on a common 0--1 scale.}
\label{fig:input_scores}
\end{figure}

\subsection{Assembly with Supplied Parts}

We use the \engineering{} results above as the baseline for generation from scratch. In the Given-Parts setting, we provide the same descriptions along with the exact STEP solids for every occurrence, including repeated copies. We withhold the reference placements and joints. The generator must import, place, and connect the supplied parts while preserving their geometry.

\begin{table}[!t]
\centering\small
\setlength{\tabcolsep}{3pt}
\begin{tabular*}{\columnwidth}{@{\extracolsep{\fill}}lrrrrr@{}}
\toprule
Condition & SUC & $R$ & $P$ & $F$ & $K$\\
\midrule
From scratch & 96.5\% & 0.736 & 0.420 & 0.969 & 0.719\\
Given-Parts & 99.5\% & 0.910 & 0.773 & 0.975 & 0.884\\
\bottomrule
\end{tabular*}
\caption{Effect of supplying the part geometry. SUC covers all 200 cases. The four mechanical scores use the 192 cases evaluated successfully in both conditions.}
\label{tab:givenparts}
\end{table}

Supplying the parts improves relative pose the most (Table~\ref{tab:givenparts}). The mean $P$ rises from 0.420 to 0.773, compared with gains of 0.174 in connectivity and 0.165 in kinematics. For the hand tool in Figure~\ref{fig:qualitative}, both generation from scratch and Given-Parts recover the fixed joint between the shaft and the handle. Supplying the original solids improves the placement of the shaft relative to the handle, raising $P$ from 0.639 to 1.000.

\subsection{CAD Backend Comparison}

We generate Python programs for SimpleCADAPI, FreeCAD 1.0, and CadQuery 2.8 on a shared set of 200 assemblies with fixed, revolute, and prismatic joints and no enabled motion limits. We use the same engineering descriptions across all three backends. For SimpleCADAPI, we provide detailed API documentation and function signatures. For FreeCAD and CadQuery, we provide instructions on how to represent assemblies and joints for evaluation, along with one Python example for each backend. SimpleCADAPI and FreeCAD store joints in native assembly objects, while CadQuery programs declare joint metadata explicitly. The adapters described in Section~\ref{sec:evaluation} extract part geometry, placements, and joint attributes in a common format for evaluation.

\begin{table}[!t]
\centering\small
\begin{tabular*}{\columnwidth}{@{\extracolsep{\fill}}lccc@{}}
\toprule
Metric & SimpleCADAPI & FreeCAD & CadQuery\\
\midrule
SUC & \textbf{97.5\%} & 93.0\% & 90.5\%\\
AQS & 0.655 & 0.629 & \textbf{0.680}\\
\midrule
$G$ & 0.460 & \textbf{0.481} & 0.464\\
$R$ & 0.737 & 0.740 & \textbf{0.787}\\
$P$ & 0.401 & 0.374 & \textbf{0.420}\\
$F$ & 0.957 & 0.869 & \textbf{0.981}\\
$K$ & 0.720 & 0.679 & \textbf{0.747}\\
Part-CD$\downarrow$ & 0.0389 & 0.0379 & \textbf{0.0377}\\
\bottomrule
\end{tabular*}
\caption{CAD backends on a shared set of 200 assemblies without motion limits, using \engineering{}.}
\label{tab:backends}
\end{table}

As shown in Table~\ref{tab:backends}, SimpleCADAPI achieves the highest SUC (97.5\%), and CadQuery achieves the highest mean AQS (0.680). FreeCAD and CadQuery produce parts with nearly identical surface distances to the reference (Part-CD of 0.0379 and 0.0377). The differences become more pronounced in the assembled models. CadQuery scores higher on all four mechanical components, with the largest gains in physical consistency (0.112) and kinematics (0.069).

\subsection{Auxiliary Generation Tasks}

\textbf{Pairwise assembly generation.}
To study the effect of geometric complexity at a fixed part count, we sample 200 cases from Pairwise Assemblies. Stratified random sampling across difficulty levels and joint-type combinations yields 71 Low, 67 Middle, and 62 High cases. For each case, the generator constructs both solids and their connection from \engineering{}.

\begin{table}[!t]
\centering\small
\setlength{\tabcolsep}{3pt}
\begin{tabular*}{\columnwidth}{@{\extracolsep{\fill}}lrrrr@{}}
\toprule
Metric & Low & Middle & High & Overall\\
\midrule
SUC & 100.0\% & 97.0\% & 95.2\% & 97.5\%\\
AQS & 0.804 & 0.742 & 0.751 & 0.767\\
\midrule
$G$ & 0.700 & 0.471 & 0.418 & 0.538\\
$R$ & 1.000 & 1.000 & 1.000 & 1.000\\
$P$ & 0.365 & 0.387 & 0.466 & 0.403\\
$F$ & 1.000 & 1.000 & 1.000 & 1.000\\
$K$ & 0.955 & 0.849 & 0.870 & 0.894\\
Part-CD$\downarrow$ & 0.0262 & 0.0323 & 0.0367 & 0.0314\\
\bottomrule
\end{tabular*}
\caption{Pairwise assemblies generated from \engineering{}, grouped by the combined face and edge count of the two parts.}
\label{tab:pairwise}
\end{table}

Codex achieves 97.5\% SUC and a mean AQS of 0.767 on the two-part cases (Table~\ref{tab:pairwise}). With only one possible pair, all 195 successfully evaluated outputs recover the expected connection ($R=1.000$), while their mean relative pose score is 0.403.

The largest difference across difficulty levels lies in connectivity for complete assemblies (Table~\ref{tab:complete_difficulty}) and in part geometry for two-part assemblies. As the combined number of B-Rep faces and edges increases from the Low to the High group, $G$ decreases from 0.700 to 0.418 and Part-CD increases from 0.0262 to 0.0367. The Middle and High groups have similar AQS because the higher relative pose score in the High group offsets the lower part overlap.

\textbf{Functional synthesis.}
We evaluate all 57 functional specifications by rebuilding each generated mechanism under nominal and held-out settings. The generator selects the part geometry and arrangement, and the evaluator checks whether the resulting mechanism produces the required response as the design parameters and drive inputs change.

\begin{table}[!t]
\centering\small
\begin{tabular*}{\columnwidth}{@{\extracolsep{\fill}}lrr@{}}
\toprule
Mechanism family & FQ & FSR\\
\midrule
Serial transmission & 0.933 & 23/29\\
Branched mechanism & 0.875 & 14/16\\
Nonlinear motion profile & 0.847 & 3/5\\
Closed-loop mechanism & 1.000 & 4/4\\
Multi-input serial mechanism & 1.000 & 3/3\\
\midrule
Overall & 0.916 & 47/57\\
\bottomrule
\end{tabular*}
\caption{Functional Synthesis by mechanism family. FQ is averaged over scored outputs. FSR gives the number of cases passing all mandatory checks over the total number of cases.}
\label{tab:functional}
\end{table}

As shown in Table~\ref{tab:functional}, 47 of the 57 cases pass every mandatory check (FSR of 82.5\%), and the 53 scored outputs achieve a mean FQ of 0.916. These include successful designs for all four closed-loop mechanisms and all three multi-input serial mechanisms.

The belt transmission in Figure~\ref{fig:functional_belt} illustrates how the tests separate layout from motion. Changing the layout scale moves the pulley centers, while changing the transmission ratio alters the output angle for the same input rotation. The generated mechanism satisfies both the position and angular response requirements across the tested settings, achieving an FQ of 1.000.

\endgroup
\section{Discussion}
\label{sec:discussion}

Separating geometry from mechanical relations makes assembly quality easier to interpret. Similar part shapes can coexist with different connectivity, placement, or motion. The five component scores ($G$, $R$, $P$, $F$, and $K$) reveal these differences even when aggregate AQS is similar. Paired inputs vary the supplied information, while Given-Parts provides exact components for assembly. For the eight models in Table~\ref{tab:systems_models}, we keep the engineering descriptions and CAD-based metrics fixed. The potential influence of GPT-generated descriptions on comparisons across model families remains to be investigated.

The meaning of a high score depends on the task. Reference-based scores measure reconstruction fidelity, so a different design can satisfy an underspecified natural description without matching the reference closely. Engineering descriptions reduce this ambiguity by specifying additional dimensions and relations. Functional Synthesis addresses the complementary case in which different geometries are accepted through a shared behavior contract.

Both forms of evaluation concern rigid geometry, constraints, and kinematics. Extending the behavior specifications to loads, friction, material response, and manufacturing requirements would broaden the engineering properties that can be assessed. The common CAD representation provides a basis for connecting those tests to the same part-level geometric evidence.

\section{Conclusion}

\benchmark{} evaluates the shapes of individual parts and how they fit, connect, and move within a generated CAD assembly. Two-part assemblies isolate individual connections, and executable specifications test how mechanisms respond to changes in design parameters and drive inputs.

Our comparisons of language models and CAD backends show that similar part geometry scores can mask substantial differences in physical consistency. In our experiments with Codex, adding dimensions and joint information to natural descriptions improves physical consistency most and helps recover both the connections between parts and the motions they allow. Supplying the original parts alongside these engineering descriptions yields the largest gain in relative pose. With \engineering{} alone, connectivity accounts for 74\% of the gap in mean AQS between assemblies with two to five parts and those with 16 or more. For larger assemblies, a key challenge is therefore to identify which two part instances each joint connects.

\subsection*{Availability of data and materials}
Data will be made available on request.

\subsection*{Author contributions}
Fengxiao Fan: Writing -- review \& editing, Writing -- original draft, Software, Investigation.
Fan Sang: Writing -- original draft.
Xiaolong Yin: Writing -- original draft.
Ruofeng Tong: Conceptualization.
Min Tang: Conceptualization.
Peng Du: Conceptualization.

\subsection*{Acknowledgements}
This research is supported in part by the Leading Goose R\&D Program of Zhejiang
under Grant No.~2024C01103.

\subsection*{AI Use Statement}
The authors used OpenAI Codex to improve the clarity and readability of the
English prose. They reviewed the suggested revisions, edited the manuscript
as needed, and take full responsibility for its content.

\subsection*{Declaration of competing interest}
The authors declare that they have no known competing financial interests or
personal relationships that could have appeared to influence the work reported
in this paper.

\renewcommand{\bibfont}{\normalsize}
\setlength{\bibsep}{2pt plus 1pt minus 1pt}
\renewcommand{\bibsection}{\section*{References}\phantomsection\addcontentsline{toc}{section}{References}}
\newcommand{\doi}[1]{\href{https://doi.org/#1}{\nolinkurl{doi:#1}}}

\onecolumn
\appendix
\titleformat{\section}{\large\bfseries}{\thesection}{.65em}{}
\titleformat{\subsection}{\normalsize\bfseries}{\thesubsection}{.65em}{}
\setlength{\intextsep}{8pt}
\numberwithin{equation}{section}
\renewcommand{\theequation}{\thesection\arabic{equation}}
\numberwithin{table}{section}
\renewcommand{\thetable}{\thesection\arabic{table}}
\numberwithin{figure}{section}
\renewcommand{\thefigure}{\thesection\arabic{figure}}
\section*{Appendix}
\section{Response to Controlled Assembly Changes}
\label{sec:metric_controls}

\begin{figure}[!htbp]
\centering
\includegraphics[width=\linewidth]{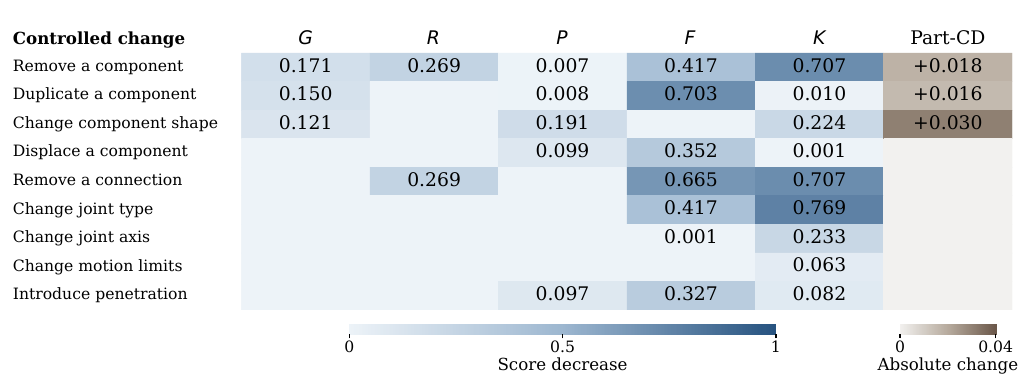}
\caption{Metric responses to controlled CAD errors. Each row averages ten paired comparisons with the unmodified mechanisms. The first five columns show score decreases from baseline. The last column shows the signed change in normalized Part-CD (perturbed minus baseline), with color indicating its magnitude. Values that round to zero are not printed.}
\label{fig:controls}
\end{figure}

We construct ten serial CAD mechanisms with three to five components, varying the part shapes and the combinations of revolute and prismatic joints. Starting from each unmodified mechanism, we introduce one change at a time and score the resulting assembly against that baseline. Figure~\ref{fig:controls} summarizes the responses to errors in geometry, placement, and joint behavior.

Removing a connection reduces $R$ without altering the solids. The drop is larger in smaller mechanisms, where the missing connection accounts for a greater fraction of the reference graph. Changes to the joint axis or motion limits also leave the part geometry unchanged but reduce kinematic quality. Displacing a component affects both relative pose and physical consistency. Renaming occurrences, moving the assembly as a whole, or uniformly rescaling it leaves the scores unchanged at the displayed precision.

\section{Generation Cost Across Language Models}
\label{sec:model_cost}

\begin{figure}[!htbp]
\centering
\includegraphics[width=\linewidth]{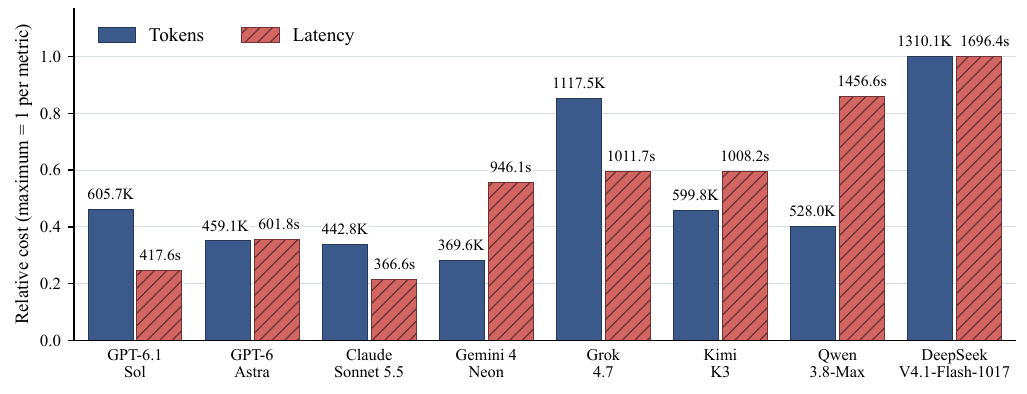}
\caption{Mean token usage and generation latency per successfully evaluated case in the CAD-Agent language-model comparison.}
\label{fig:model_cost}
\end{figure}

To compare generation costs across the eight models in Table~\ref{tab:systems_models}, we report mean token usage and latency per successfully evaluated assembly (Figure~\ref{fig:model_cost}). Token usage is the sum of input and output tokens across all calls in a run. Latency is the elapsed time for that run, including model inference, code execution, and rendering but excluding scoring.

Gemini~4 Neon uses the fewest tokens per assembly (369.6K), while Claude Sonnet~5.5 has the lowest latency (366.6\,s). DeepSeek-V4.1-Flash-1017 uses the most tokens and takes the longest, yet has the lowest mean AQS (0.462). GPT-6~Astra achieves the highest mean AQS (0.662) with the third-lowest token count and the third-shortest generation time.

\clearpage
\section{Additional Dataset Details}
\label{sec:dataset_details}

\subsection{Composition and Distributions}

\begin{figure}[!htbp]
\centering
\includegraphics[width=\linewidth]{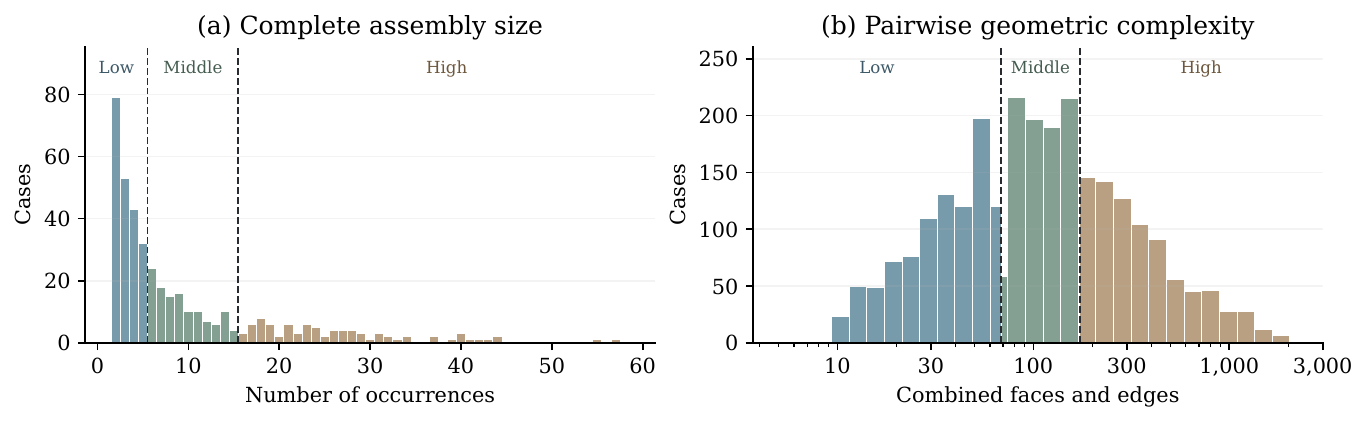}
\caption{Complexity distributions for the real-assembly datasets. Complete Assemblies is stratified by occurrence count, while Pairwise Assemblies uses combined face and edge count. Dashed lines separate difficulty levels. Panel (b) uses a logarithmic horizontal axis.}
\label{fig:dataset_distributions}
\end{figure}

Table~\ref{tab:dataset_structure} summarizes per-case structural properties across the three datasets. Complete Assemblies contains 3,961 occurrences and 3,404 part definitions, counted separately within each assembly. In 113 of the 411 assemblies, at least one part definition is used by multiple occurrences. Pairwise Assemblies contains 4,518 alternative connection annotations across 2,668 cases. Figure~\ref{fig:dataset_distributions} shows the two datasets' complexity distributions, and Table~\ref{tab:joint_distribution} reports their joint-type coverage.

The 57 functional cases comprise 29 serial, 16 branched, 4 closed-loop, 3 multiple-input, and 5 nonlinear-profile mechanisms. Each specifies three to six required components.

Both text profiles cover every real-assembly case. Natural-Text and Engineering-Text average 187 and 279 words for complete assemblies, and 175 and 214 words for two-part assemblies, respectively, measured in whitespace-separated words.

\begin{table}[!htbp]
\centering\small
\begin{tabular*}{\textwidth}{@{\extracolsep{\fill}}llrrrr@{}}
\toprule
Dataset & Per-case property & Min. & Median & Mean & Max.\\
\midrule
Complete Assemblies & Occurrences & 2 & 5 & 9.6 & 57\\
 & Distinct parts & 2 & 5 & 8.3 & 57\\
 & Joints & 1 & 3 & 5.9 & 41\\
\midrule
Pairwise Assemblies & Faces + edges & 10 & 101.5 & 186.3 & 1,852\\
 & Connection alternatives & 1 & 1 & 1.7 & 60\\
\midrule
Functional Synthesis & Required components & 3 & 5 & 4.5 & 6\\
\bottomrule
\end{tabular*}
\caption{Per-case structural statistics over all three datasets. Distinct parts are counted within each assembly; occurrences include repeated uses of a part.}
\label{tab:dataset_structure}
\end{table}

\begin{table}[!htbp]
\centering\small
\begin{tabular*}{\textwidth}{@{\extracolsep{\fill}}lrrrr@{}}
\toprule
Joint type & Complete cases & Complete (\%) & Pairwise cases & Pairwise (\%)\\
\midrule
Fixed & 248 & 60.3 & 1,453 & 54.5\\
Revolute & 222 & 54.0 & 814 & 30.5\\
Prismatic & 66 & 16.1 & 168 & 6.3\\
Cylindrical & 35 & 8.5 & 210 & 7.9\\
Planar & 3 & 0.7 & 34 & 1.3\\
Ball & 7 & 1.7 & 13 & 0.5\\
Pin-slot & 7 & 1.7 & 7 & 0.3\\
\bottomrule
\end{tabular*}
\caption{Number of assemblies with each joint type. Each assembly is counted once per type and may appear in multiple rows. For pairwise assemblies, a type is counted if it is one of the reference connection options.}
\label{tab:joint_distribution}
\end{table}

\clearpage
\begingroup
\setlength{\intextsep}{4pt}
\subsection{Geometric Overview}

Figure~\ref{fig:difficulty_montage} shows both real-assembly datasets, with each assembly rescaled uniformly for display.

\begin{figure}[!htbp]
\centering
\includegraphics[width=0.95\linewidth]{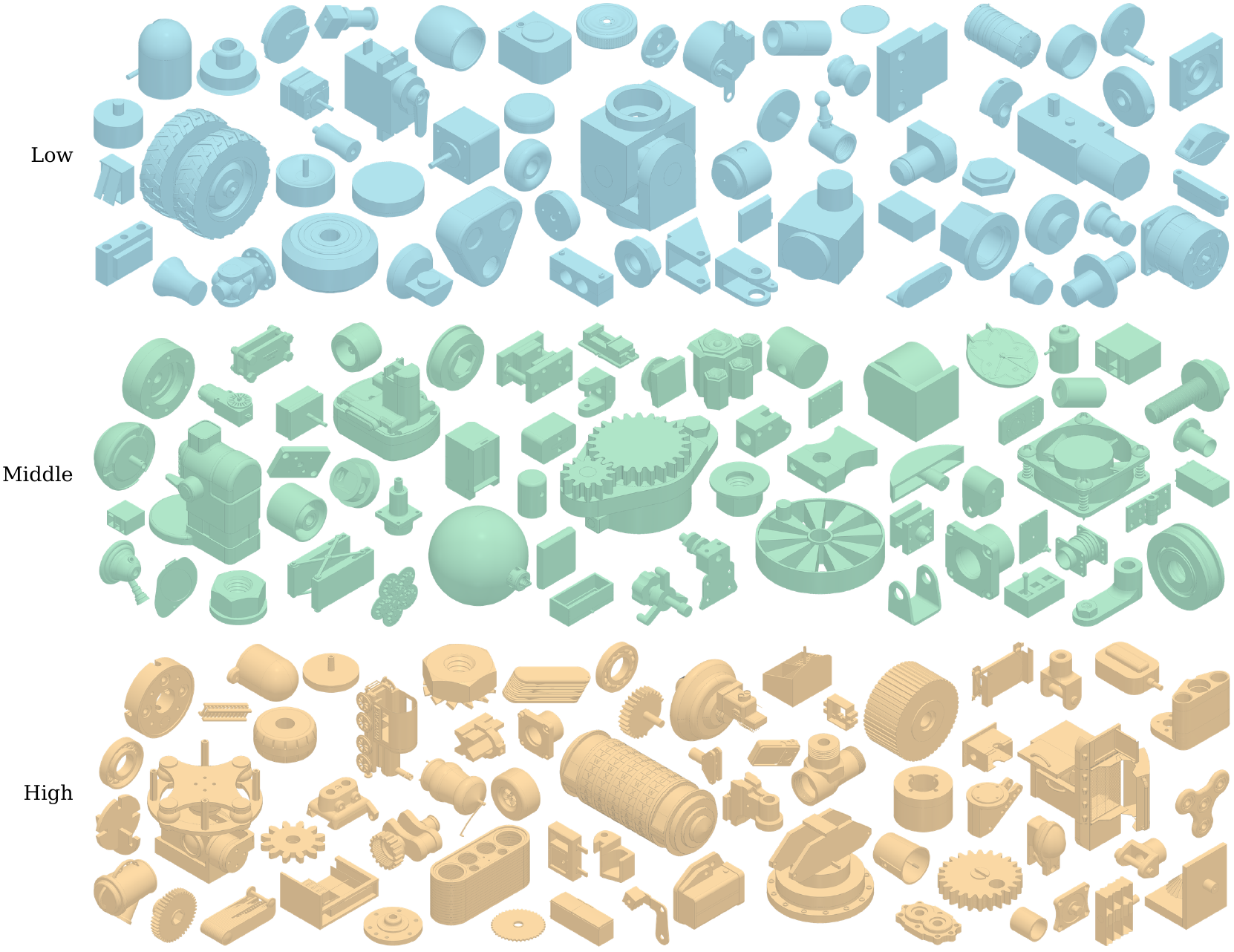}
\caption{STEP renders of 180 reference assemblies. Each tier shows 18 complete assemblies and 42 two-part assemblies. Light cyan, mint green, and apricot indicate Low, Middle, and High difficulty, respectively.}
\label{fig:difficulty_montage}
\end{figure}

\FloatBarrier
\subsection{Functional Synthesis Example}
\label{sec:functional_example}

Case \mbox{functional-00001} asks for two belt-coupled pulleys on a grounded base. The generator must accommodate layout scales $s_{\mathrm{layout}}\in[0.8,1.25]$, transmission ratios $r_{\mathrm{belt}}\in[1.2,2.4]$, and input angles from $-45^\circ$ to $45^\circ$.

The evaluator varies $s_{\mathrm{layout}}$ and $r_{\mathrm{belt}}$ and checks pulley locations, interference, and the output law $\theta_{\mathrm{out}}=\theta_{\mathrm{in}}/r_{\mathrm{belt}}$. The same $32^\circ$ input requires $20^\circ$ of output rotation at $r_{\mathrm{belt}}=1.6$ but $16^\circ$ at $r_{\mathrm{belt}}=2.0$ (Figure~\ref{fig:functional_belt}).

\begin{figure}[!htbp]
\centering
\includegraphics[width=\linewidth]{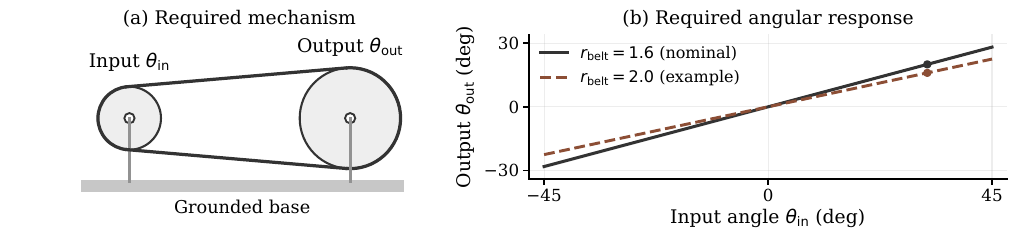}
\caption{Belt transmission schematic and its specified angular response at two ratios.}
\label{fig:functional_belt}
\end{figure}
\FloatBarrier
\endgroup

\clearpage
\section{Paired Description Examples}
\label{sec:annotation_examples}

The following examples show how the two text profiles describe the same reference at different levels of detail. Both profiles state the component inventory and visible arrangement; Engineering-Text additionally specifies selected dimensions and mechanical relationships. The descriptions are complete dataset entries for a three-component assembly and a two-part case with alternative connections.

\subsection{Complete-assembly Example}

\begin{figure}[!htbp]
\centering
\begin{minipage}[c]{0.36\linewidth}
\centering
\includegraphics[width=\linewidth]{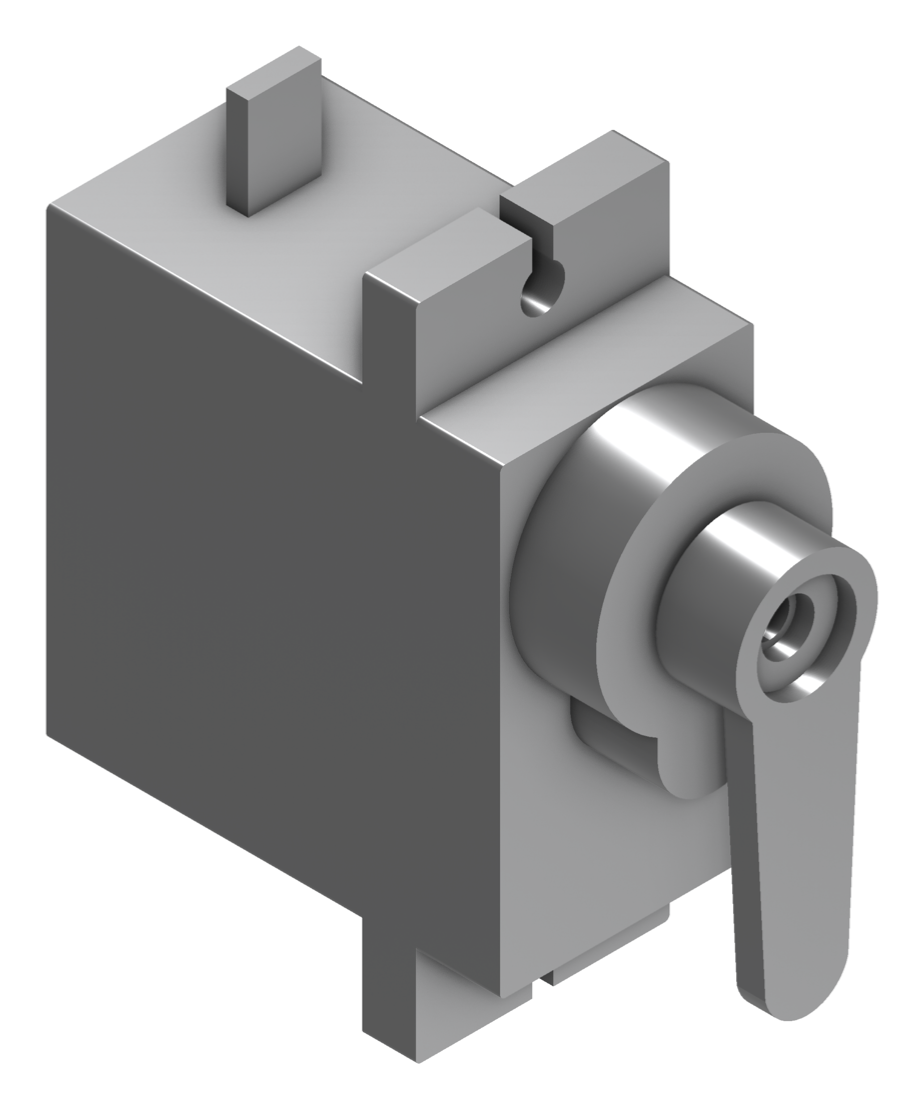}
\par\medskip
{\small assembly-00140\\Low difficulty}
\end{minipage}\hfill
\begin{minipage}[c]{0.61\linewidth}
\fontsize{9}{10.6}\selectfont
\setlength{\parindent}{0pt}
\textbf{Natural-Text}\par\smallskip
Create a levered block assembly with 3 total part occurrences and 3 unique part geometries. There are no repeated part geometries, so all 3 occurrences are singletons: one main body, one straight cylindrical shaft, and one lever-like part. Build the main body around a tall rectangular block with flat rectangular faces and sharp outside edges. On the upper broad face, add a small raised rectangular pad separate from the upper lug pair. At the upper end region, form two upright rectangular lugs above the main block, separated by a narrow vertical gap; include a rounded notch at the lower portion of that gap. At the lower end of the main body, include two downward rectangular foot-like projections separated by a central opening. Add a cylindrical boss projecting from one side of the rectangular block, positioned near the upper portion rather than near the lower feet. Place the lever outside that side face, coaxial with the cylindrical side boss. Shape the lever as a circular eye with a through-opening at one end and an elongated rounded rectangular arm extending from it. Place the straight cylindrical shaft along the apparent axis of the lever eye.
\par\medskip

\textbf{Engineering-Text}\par\smallskip
Create a levered block assembly with exactly 3 total part occurrences and 3 unique part geometries: one main body, one straight cylindrical shaft, and one lever-like part. Each geometry occurs once; there are no repeated parts. Keep the complete assembly within an overall envelope of approximately 12.5 \(\times\) 31.2 \(\times\) 32.6 mm. Build the main body within approximately 12.5 \(\times\) 26.65 \(\times\) 32.6 mm as a tall rectangular block with flat rectangular faces and sharp outside edges. On its upper broad face, add a small raised rectangular pad separate from the upper lug pair. Form two upright rectangular lugs at the upper end, separated by a narrow vertical gap with a rounded notch at its lower portion. At the lower end, include two downward rectangular foot-like projections separated by a central opening. Add a cylindrical boss of approximately 2.46 mm radius projecting from one side near the upper portion. Ground the main body. Make the straight cylindrical shaft approximately 4.92 mm in diameter and 17.72 mm long. Place it through the main body and side boss axis, and connect it to the main body with one revolute joint limited to rotation from -150\(^{\circ}\) to +150\(^{\circ}\). Shape the lever-like part within approximately 7.0 \(\times\) 3.91 \(\times\) 19.58 mm as a circular eye with a coaxial through-opening at one end and an elongated rounded rectangular arm extending from it. Place the lever outside the boss-side face with its eye coaxial to the shaft. Connect the lever rigidly to the shaft with one fixed joint. The assembly therefore contains exactly two joints: one revolute and one fixed.
\par\medskip

\end{minipage}
\caption{Paired text inputs for assembly-00140. The housing, shaft, and lever share one reference geometry. Engineering-Text adds dimensions, grounding, a limited revolute joint, and a fixed joint.}
\label{fig:annotation_assembly_00140}
\end{figure}

Figure~\ref{fig:annotation_assembly_00140} pairs the reference model with its two complete descriptions.

\FloatBarrier
\newpage

\subsection{Two-part Example with Alternative Connections}

\begin{figure}[!htbp]
\centering
\begin{minipage}[c]{0.36\linewidth}
\centering
\includegraphics[width=\linewidth]{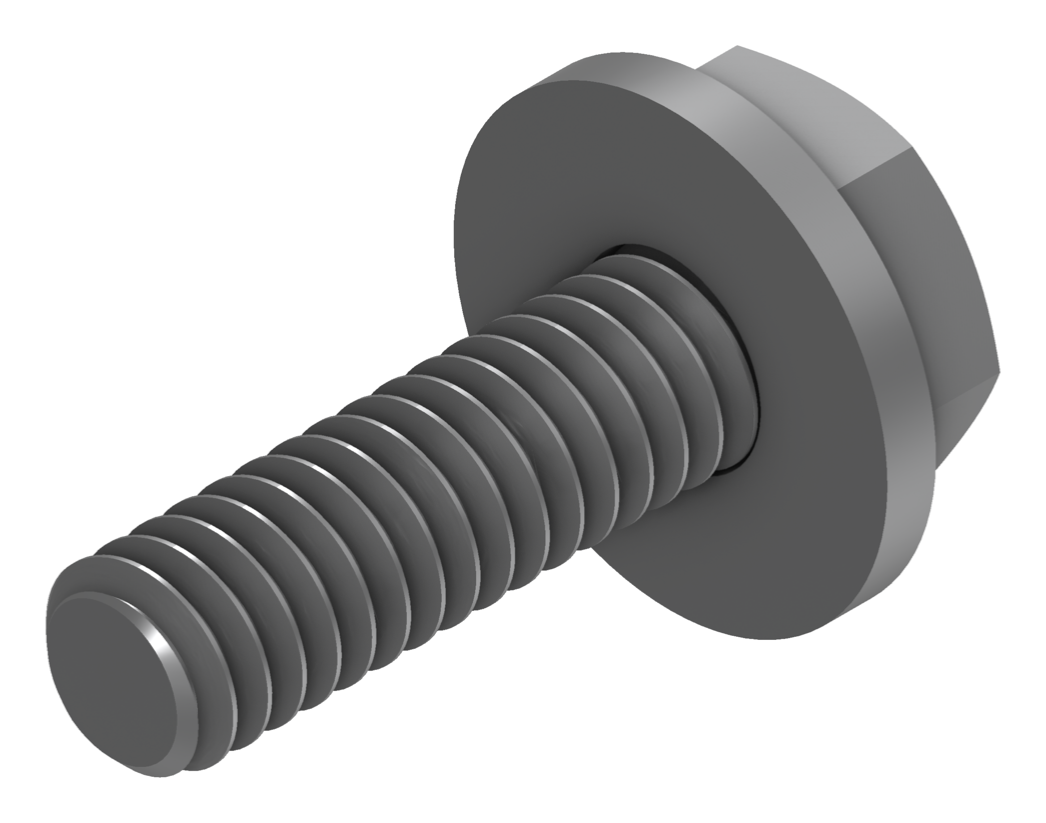}
\par\medskip
{\small pairwise-assembly-01573\\Middle difficulty}
\end{minipage}\hfill
\begin{minipage}[c]{0.61\linewidth}
\fontsize{9}{10.6}\selectfont
\setlength{\parindent}{0pt}
\textbf{Natural-Text}\par\smallskip
Generate a fastener assembly containing exactly 2 total part occurrences and 2 unique part geometries. Model the overall form as a single axial fastener stack. Include one fastener part made from a hexagonal head joined to a cylindrical shank with external threads. The threaded shank should extend axially from the head and carry a repeated helical thread pattern along most of its visible length. Include one washer part as a flat circular disk with a central through hole. Organize the parts so the washer is positioned directly under the hexagonal head, concentric with and surrounding the shank near the head end. The washer should present a broad flat contact face against the underside of the head. The assembly should read as a bolt-like threaded fastener passing through a washer, with the head at one end, the washer immediately beneath it, and the threaded shank continuing outward along the same axis.
\par\medskip

\textbf{Engineering-Text}\par\smallskip
Generate a fastener assembly containing exactly 2 total part occurrences and 2 unique part geometries: one fastener occurrence and one washer occurrence, with no grounded occurrences. Model the overall form as a single axial fastener stack within an approximately 26.59 x 15.876 x 15.876 mm envelope. Include one fastener part, approximately 26.591 x 12.832 x 11.113 mm, made from a hexagonal head joined to a cylindrical shank with external threads. The threaded shank should extend axially from the head and carry a repeated helical thread pattern along most of its visible length. Include one washer part, approximately 1.778 mm thick and 15.875 mm in outer diameter, as a flat circular disk with a central through hole approximately 6.604 mm in diameter. Position the washer directly under the hexagonal head, concentric with and surrounding the shank near the head end, with a broad flat contact face against the underside of the head. The assembly should read as a bolt-like threaded fastener passing through a washer, with the head at one end, the washer immediately beneath it, and the threaded shank continuing outward along the same axis. Connect the sole fastener occurrence and sole washer occurrence with exactly one joint relation, selected as either fixed or revolute; these alternatives are mutually exclusive and are not simultaneous joints.
\par\medskip

\end{minipage}
\caption{Paired text inputs for pairwise-assembly-01573. The fastener and washer share one reference geometry. Engineering-Text adds dimensions and specifies a choice between fixed and revolute connections.}
\label{fig:annotation_pairwise_assembly_01573}
\end{figure}

Figure~\ref{fig:annotation_pairwise_assembly_01573} pairs the reference model with its two complete descriptions.

\begin{thebibliography}{10}
\expandafter\ifx\csname urlstyle\endcsname\relax
  \providecommand{\doi}[1]{doi:\discretionary{}{}{}#1}\else
  \providecommand{\doi}{doi:\discretionary{}{}{}\begingroup
  \urlstyle{rm}\Url}\fi

\bibitem{caddesigner}
Fan F, Ni J, Yin X, Wang S, Lu X, Zou Q, Tong R, Tang M, Du P. {CADDesigner}:
  Conceptual {CAD} Model Generation with a General-Purpose Agent.
  \emph{Computer-Aided Design}, 2026, 198: 104087,
  \doi{10.1016/j.cad.2026.104087}.

\bibitem{articad}
Shui Y, Guan Y, Zhang Z, Hu J, Zhang J, Xu D, Yu Q. {ArtiCAD}: Articulated
  {CAD} Assembly Design via Multi-Agent Code Generation. arXiv preprint, 2026,
  \doi{10.48550/arXiv.2604.10992}.

\bibitem{assemcad}
Dong Y, Zou S, Li S, Deng N, Zhou H, Yang X, Cai P, Wen L, Cai X, Shi B.
  {AssemCAD}: Production-Ready {CAD} Assembly Generation from Natural Language.
  arXiv preprint, 2026, \doi{10.48550/arXiv.2607.05123}.

\bibitem{procedura}
Lin Y, Yang Y, Hu Z, Zhou M, Zhang F, Cao X, Liu J, Yao Y. {Procedura}: Agentic
  {3D} Modeling with Procedural Control. arXiv preprint, 2026,
  \doi{10.48550/arXiv.2608.26238}.

\bibitem{cadbench}
Doris AC, Sony JT, Nehme G, Syla E, Nobari AH, Ahmed F. {CADBench}: A
  Multimodal Benchmark for {AI}-Assisted {CAD} Program Generation. arXiv
  preprint, 2026, \doi{10.48550/arXiv.2605.10873}.

\bibitem{benchcad}
Zhang H, Liu K, Chen M, Li L, Yang S, Peng C, Chen H. {BenchCAD}: A
  Comprehensive, Industry-Standard Benchmark for Programmatic {CAD}. arXiv
  preprint, 2026, \doi{10.48550/arXiv.2605.10865}.

\bibitem{p3d}
Yang Y, Hu Z, Lin Y, Zhou M, Xu J, Zhang F, Liu J, Yao Y. {P3D-Bench}:
  Benchmarking {MLLMs} for Parametric {3D} Generation and Structural Reasoning.
  arXiv preprint, 2026, \doi{10.48550/arXiv.2606.11152}.

\bibitem{realcad}
Li G, Huang Z, Yu H, Long Y, Liu H, Cai L, Hong Q, Li Z, Wang W, Zhong X, Wang
  Y. {RealCADBench}: Benchmarking Parametric {CAD} Modeling from Industrial
  Design Intents. arXiv preprint, 2026, \doi{10.48550/arXiv.2609.03773}.

\bibitem{industrialcad}
Zhu H, An K, Liao Z, Qian F, Wang Z, Chen M, Ren Q. {IndustrialCAD-1400}:
  Benchmarking Detailed Industrial Assemblies from Text. arXiv preprint, 2026,
  \doi{10.48550/arXiv.2610.24789}.

\bibitem{lmbuild}
Liu J, Wang R, Qian C, Zhang X, Li S, Liu J, Shen Y, Cao X, Yao J, Li B,
  Sarikaya R, Ji H. {LMBuild}: Evaluating {LLM} Agents for Generating Buildable
  and Functional Structures. arXiv preprint, 2026,
  \doi{10.48550/arXiv.2610.04292}.

\bibitem{benchcad2}
{BenchCAD Team}. {BenchCAD 2.0}: Benchmarking Programmatic {CAD} on Real
  Engineering Work. Project report, \url{https://benchcad.com/blog/benchcad-2},
  2026.

\bibitem{joinable}
Willis KDD, Jayaraman PK, Chu H, Tian Y, Li Y, Grandi D, Sanghi A, Tran L,
  Lambourne JG, Solar-Lezama A, Matusik W. {JoinABLe}: Learning Bottom-up
  Assembly of Parametric {CAD} Joints. In \emph{Proceedings of the IEEE/CVF
  Conference on Computer Vision and Pattern Recognition}, 2022, 15849--15860,
  \doi{10.1109/CVPR52688.2022.01539}.

\bibitem{fusion}
Willis KDD, Pu Y, Luo J, Chu H, Du T, Lambourne JG, Solar-Lezama A, Matusik W.
  {Fusion 360 Gallery}: A Dataset and Environment for Programmatic {CAD}
  Construction from Human Design Sequences. \emph{ACM Transactions on
  Graphics}, 2021, 40(4): 54, \doi{10.1145/3450626.3459818}.

\bibitem{deepcad}
Wu R, Xiao C, Zheng C. {DeepCAD}: A Deep Generative Network for Computer-Aided
  Design Models. In \emph{Proceedings of the IEEE/CVF International Conference
  on Computer Vision}, 2021, 6772--6782, \doi{10.1109/ICCV48922.2021.00670}.

\bibitem{solidgen}
Jayaraman PK, Lambourne JG, Desai N, Willis KDD, Sanghi A, Morris NJW.
  {SolidGen}: An Autoregressive Model for Direct {B-rep} Synthesis.
  \emph{Transactions on Machine Learning Research}, 2023.

\bibitem{brepgen}
Xu X, Lambourne JG, Jayaraman PK, Wang Z, Willis KDD, Furukawa Y. {BrepGen}: A
  {B-rep} Generative Diffusion Model with Structured Latent Geometry. \emph{ACM
  Transactions on Graphics}, 2024, 43(4): 119, \doi{10.1145/3658129}.

\bibitem{abc}
Koch S, Matveev A, Jiang Z, Williams F, Artemov A, Burnaev E, Alexa M, Zorin D,
  Panozzo D. {ABC}: A Big {CAD} Model Dataset for Geometric Deep Learning. In
  \emph{Proceedings of the IEEE/CVF Conference on Computer Vision and Pattern
  Recognition}, 2019, 9601--9611, \doi{10.1109/CVPR.2019.00983}.

\bibitem{text2cad}
Khan MS, Sinha S, Sheikh TU, Stricker D, Ali SA, Afzal MZ. {Text2CAD}:
  Generating Sequential {CAD} Designs from Beginner-to-Expert Level Text
  Prompts. In \emph{Advances in Neural Information Processing Systems},
  volume~37, 2024, 7552--7579, \doi{10.52202/079017-0242}.

\bibitem{gencad}
Alam MF, Ahmed F. {GenCAD}: Image-Conditioned Computer-Aided Design Generation
  with Transformer-Based Contrastive Representation and Diffusion Priors. arXiv
  preprint, 2024, \doi{10.48550/arXiv.2409.16294}.

\bibitem{cadrecode}
Rukhovich D, Dupont E, Mallis D, Cherenkova K, Kacem A, Aouada D. {CAD-Recode}:
  Reverse Engineering {CAD} Code from Point Clouds. In \emph{Proceedings of the
  IEEE/CVF International Conference on Computer Vision}, 2025, 9801--9811,
  \doi{10.1109/ICCV51701.2025.00914}.

\bibitem{cadcodeverify}
Alrashedy K, Tambwekar P, Zaidi ZH, Langwasser M, Xu W, Gombolay M. Generating
  {CAD} Code with Vision-Language Models for {3D} Designs. In \emph{Proceedings
  of the International Conference on Learning Representations}, 2025,
  52236--52262.

\bibitem{tracecad}
Fan F, Ni J, Sang F, Yin X, Liu Y, Tong R, Tang M, Du P. {TraceCAD}:
  Trace-Guided Repair for Agentic {CAD} Generation. arXiv preprint, 2026,
  \doi{10.48550/arXiv.2608.03062}.

\bibitem{embodied}
Liu F, Zhou H, Hao F, Yang L. Embodied {CAD}: Solver-Grounded {LLM} Agents for
  Parametric {B-Rep} Assembly Modeling. arXiv preprint, 2026,
  \doi{10.48550/arXiv.2606.31252}.

\bibitem{text2cadbench}
Wang L, Meng H, Xiang Z, Liu J, Zhou P, Chen L, Tang Y. {Text2CAD-Bench}: A
  Benchmark for {LLM}-based Text-to-Parametric {CAD} Generation. arXiv
  preprint, 2026, \doi{10.48550/arXiv.2605.18430}.

\bibitem{muse}
Dong X, Zeng C, Li Z, Wu XM. {MUSE}: Benchmarking Assembly Structure and
  Interface Geometry in Multi-Component Text-to-{CAD} Generation. arXiv
  preprint, 2026, \doi{10.48550/arXiv.2605.28579}.

\bibitem{cadeng}
Singh H, Dubey A, Amador~Herrera JA. {CADEngBench}: It Looks Like {CAD}, but
  Does It Work? Evaluating Parametric Design, Assembly Reasoning, and Physics
  Simulation. arXiv preprint, 2026, \doi{10.48550/arXiv.2608.09296}.

\bibitem{cadtests}
Mallis D, Wang M, Karadeniz AS, Ricci E, Kacem A, Aouada D. Text-to-{CAD}
  Evaluation with {CADTests}. arXiv preprint, 2026,
  \doi{10.48550/arXiv.2605.07807}.

\bibitem{icp}
Besl PJ, McKay ND. A Method for Registration of {3-D} Shapes. \emph{IEEE
  Transactions on Pattern Analysis and Machine Intelligence}, 1992, 14(2):
  239--256, \doi{10.1109/34.121791}.

\bibitem{assignment}
Kuhn HW. The Hungarian Method for the Assignment Problem. \emph{Naval Research
  Logistics Quarterly}, 1955, 2(1--2): 83--97, \doi{10.1002/nav.3800020109}.

\end{thebibliography}
\end{document}